\documentclass[preprint,12pt,a4paper]{elsarticle}
\usepackage[a4paper,margin=25mm]{geometry}
\usepackage{graphicx}
\usepackage{amsmath,amssymb}
\usepackage{bm}
\usepackage{booktabs}
\usepackage{xcolor}
\usepackage{siunitx}
\usepackage{listings}
\usepackage{float}
\usepackage[ruled,vlined,linesnumbered]{algorithm2e}
\usepackage[colorlinks=true,allcolors=blue]{hyperref}

\definecolor{codebg}{gray}{0.96}
\definecolor{codekw}{rgb}{0.13,0.29,0.53}
\definecolor{codecom}{rgb}{0.40,0.50,0.40}
\definecolor{codestr}{rgb}{0.63,0.13,0.13}
\lstdefinestyle{becgpp}{
  language=Python, basicstyle=\ttfamily\small, backgroundcolor=\color{codebg},
  keywordstyle=\color{codekw}\bfseries, commentstyle=\color{codecom}\itshape,
  stringstyle=\color{codestr}, showstringspaces=false, columns=fullflexible,
  breaklines=true, frame=single, framesep=4pt, rulecolor=\color{gray!40},
  aboveskip=6pt, belowskip=4pt, xleftmargin=6pt, xrightmargin=2pt}
\graphicspath{{figs/}}

\newcommand{\Lz}{\hat{L}_z}
\newcommand{\ii}{\mathrm{i}}
\newcommand{\dd}{\mathrm{d}}
\newcommand{\vr}{\mathbf{r}}
\newcommand{\GC}{G_{\mathrm{C}}}
\newcommand{\wLLL}{w_{\mathrm{LLL}}}
\newcommand{\becgpp}{\textsc{becGPP}}
\newcommand{\becver}{1.2.2}
\newcommand{\becrc}{1.2.2rc1}

\journal{Computer Physics Communications}

\begin{document}

\begin{frontmatter}

\title{\becgpp: a GPU spectral solver for ground states of trapped, rotating and self-gravitating condensates}

\author[a,c]{Bao-Duy Le}
\ead{24130012@student.hcmus.edu.vn}
\author[b,c]{Dinh-Thi Nguyen\corref{cor1}}
\ead{ndthi@hcmus.edu.vn}
\cortext[cor1]{Corresponding author.}
\address[a]{Faculty of Physics and Engineering Physics, University of Science, Ho Chi Minh City, Vietnam}
\address[b]{Faculty of Mathematics and Computer Science, University of Science, Ho Chi Minh City, Vietnam}
\address[c]{Vietnam National University, Ho Chi Minh City, Vietnam}

\begin{abstract}
We present \becgpp, a GPU program for minimizing the Gross--Pitaevskii--Poisson energy with rotation, power-law trapping, two- and three-body contact terms, and a user-selected long-range kernel: Newton $1/r$ in two or three dimensions, the planar logarithm, or the quasi-two-dimensional Newton kernel of a pancake of finite thickness. A preconditioned nonlinear conjugate-gradient method combines spectral kinetic and rotation operators with zero-padded free-space convolution, cell-averaged kernels and accurate self-cell averages. Returned states carry residual and virial diagnostics and, where applicable, a Thomas--Fermi reference. Analytic Gaussian and Landau-level checks test the operators; grid studies measure second-order convergence of the cell-averaged Newton and logarithmic kernels and of the trapped three-dimensional energy. Reference calculations reproduce the extrapolated Schr\"odinger--Newton energy to $10^{-4}$ and approach the Thomas--Fermi polytrope at strong repulsion. Non-rotating energies agree with an independently written imaginary-time solver to a few parts in $10^{10}$; ten same-grid energies agree with a separate NumPy/SciPy L-BFGS calculation to better than $10^{-8}$, while their stricter residual targets remain unattained. Examples cover vortex lattices, cubic--quintic droplets and trapped and free self-gravitating condensates. The contribution is a configurable implementation and verification workflow across these regimes. Configurations, versioned raw results and saved states accompany the program.
\end{abstract}


\end{frontmatter}

\section*{Program summary}
\newcommand{\PS}[2]{\par\smallskip\noindent\emph{#1:}\ \ignorespaces #2\par}
\begingroup\sloppy
\PS{Program title}{\becgpp}
\PS{CPC Library link to program files}{}
\PS{Developer's repository link}{\url{https://github.com/Duyle0503/becGPP}}
\PS{Licensing provisions}{MIT}
\PS{Programming language}{Python~3 (3.9 or newer)}
\PS{External routines/libraries}{PyTorch ($\ge2.0$), NumPy, Matplotlib; PyYAML for YAML files, and pytest and SciPy for tests and independent verification are optional}
\PS{Supplementary material}{Reproducibility data: configurations, raw results and saved states behind every table and figure, with the version of the program that produced them.}
\PS{Nature of problem}{Computation of low-energy stationary states of the general Gross--Pitaevskii--Poisson equation for a Bose--Einstein condensate in a power-law trap $c\,r^{s}$ ($c=\tfrac12$ by default; $s\ge0$, $s=0$ is untrapped), with two-body ($\beta_2$) and three-body ($\beta_3$) contact interactions, an optional long-range interaction of strength $\GC$ with a user-selected kernel (Newton $1/r$ in 3D, Poisson $-\ln r$ in 2D, or the quasi-two-dimensional Newton kernel of a pancake with axial width $l_z$, whose thin-disc limit is a planar $1/r$), in a frame rotating at rate $\Omega$. The wavefunction and its self-consistent potential must be solved together. In the harmonic trap at critical rotation, kinetic-plus-trap and rotational energies combine into a degenerate Landau-level structure, so interactions determine localization within the lowest level.}
\PS{Solution method}{Constrained minimization of the energy functional on the unit sphere by a preconditioned nonlinear conjugate-gradient method (Polak--Ribi\`ere with restarts) with an adaptive Sobolev metric, a Barzilai--Borwein trial step and Armijo backtracking; spectral (FFT) evaluation of the kinetic and $\Lz$ operators; long-range potential by zero-padded linear convolution with a Gauss--Legendre cell-averaged free-space kernel and an exact self-cell average. An analytic validation gate (Gaussian potentials of all kernels, their convergence order, and single-particle Landau-level identities) and an automatic grid/box/padding convergence sweep are included, together with a Thomas--Fermi dispatcher covering the trapped, self-bound and compressed regimes. GPU execution and checkpoint/resume are supported.}
\PS{Additional comments and restrictions}{The program minimizes the energy for stationary states; it does not evolve real-time dynamics. The largest grid is set by device memory. The quasi-two-dimensional kernel assumes a frozen Gaussian axial profile of fixed width; its thin-disc $1/r$ limit differs from the two-dimensional Poisson kernel $-\ln r$. Rotation requires sufficient confinement: for $\Omega\ne0$ the trap must have $s>2$, or $s=2$ with $\Omega^2\le2c$; the program warns outside this range. These are necessary confinement conditions, not a general existence theorem for every contact coupling. Residual, box and grid checks are required, and selecting the lowest energy among tested seeds does not certify a global minimum.}
\par\endgroup

\section{Introduction}
\label{sec:intro}

Self-gravitating Bose--Einstein condensates appear in two currently active settings: as a model of ultralight (``fuzzy'') bosonic dark matter, where a galactic halo is a gravitationally bound condensate whose de~Broglie wavelength suppresses small-scale structure~\cite{Hui2017,Chavanis2011,Bohmer2007}, and, in the laboratory analogue, as trapped condensates with engineered long-range couplings, including a laser-induced $1/r$ attraction~\cite{ODell2000}. Rotation adds vortices; when the rotation rate approaches the transverse trap frequency the condensate enters the lowest Landau level (LLL) and forms an Abrikosov lattice~\cite{Fetter2009,Cooper2008,Abrikosov1957,AboShaeer2001}, and the same vortex physics has been studied for rotating self-gravitating haloes~\cite{Kain2010,RindlerDaller2012} and, recently, around supermassive black holes~\cite{Korshynska2025}. A separate line of work concerns self-bound quantum droplets stabilized by a competition between attractive two-body and repulsive three-body (or beyond-mean-field) terms~\cite{Semeghini2018,Mithun2013}. All three share one mean-field description: a Gross--Pitaevskii equation with a nonlinear local term, a rotation term, and, for the gravitational and droplet problems, a long-range or higher-order interaction.

Software for these problems has grown along separate lines. The trap-BEC packages solve the local Gross--Pitaevskii equation efficiently in one to three dimensions, with rotation in several of them: the Fortran/C programs of Muruganandam and Adhikari~\cite{Muruganandam2009}, the Matlab toolbox GPELab~\cite{Antoine2014}, the spectral rotating-BEC solvers of Bao and co-workers~\cite{Bao2006,BaoCai2013}, the HPC pseudo-spectral code BEC2HPC~\cite{Gaidamour2021,Gaidamour2026}, and the CUDA solver GPUE~\cite{Schloss2018}, which targets vortex dynamics on the GPU. Nonlocal interactions entered this line through GPELab, whose nonlinearity may be a user-defined nonlocal (dipolar) term evaluated on its periodic pseudo-spectral grid~\cite{Antoine2014}, the dipolar programs of Kumar \emph{et al.}~\cite{Kumar2015} and their CUDA version~\cite{Loncar2016}, and through the nonuniform-FFT method of Bao \emph{et al.}~\cite{BaoJiang2015}, which treats Coulomb-type and dipolar kernels in free space. On the astrophysical side, Schr\"odinger--Poisson solvers for fuzzy dark matter such as PyUltraLight~\cite{Edwards2018} and the $\psi$DM module of GAMER-2~\cite{Schive2018} evolve self-gravitating scalar fields in real time on cosmological boxes, and the \textsc{bec3p} code of Madarassy and Toth~\cite{Madarassy2013} couples the Gross--Pitaevskii and Poisson equations for a trapped condensate in three dimensions by real-time Crank--Nicolson stepping with a relaxation Poisson solve on the CPU.
These programs address complementary tasks and geometries. The workflow targeted here is \emph{stationary energy minimization} while changing the trap, rotation, two- and three-body contact terms and the long-range kernel through configuration rather than a new solver implementation. A common implementation is particularly useful for comparing a rotating self-gravitating condensate, a cubic--quintic droplet with a long-range tail and a frozen-axial pancake model with the same normalization, diagnostics and convergence checks.

\becgpp\ provides this workflow in double precision on a GPU or CPU. Its dimension $d$, trap exponent $s$, contact strengths $\beta_2,\beta_3$, rotation $\Omega$ and kernel are independent configuration parameters of one functional. The minimizer builds on the preconditioned nonlinear conjugate-gradient method of Antoine, Levitt and Tang~\cite{AntoineLevitt2017}, also implemented for the local rotating problem in BEC2HPC~\cite{Gaidamour2021}. Preconditioned conjugate gradients have already been combined with nonlocal dipolar interactions and kernel truncation~\cite{AntoineTangZhang2018}; neither PCG itself nor its use with a nonlocal interaction is claimed as new here. The software contribution is their integration with a common isolated-domain, cell-averaged convolution for Newton, logarithmic and finite-width quasi-two-dimensional kernels, accurate singular self-cells, kernel-specific virial diagnostics, a Thomas--Fermi (TF) dispatcher and reproducible input/output for each run. This combination allows the physical interaction to be changed while retaining the same operator and minimization interfaces and validation machinery.

Two implementation choices distinguish the minimization path: the shifted-Laplacian metric uses a bulk estimate of local amplitude stiffness, including the long-range potential, and the initial line-search step uses a Barzilai--Borwein estimate followed by Armijo backtracking. These are practical choices whose definitions and safeguards are given in Sec.~\ref{sec:methods}; they are not assumed to be uniformly better than the energy-based shifts or second-variation trial steps of earlier methods. The independent energies, analytic checks, grid and box studies, and measured workload-dependent timings assess the resulting implementation. The physical examples reproduce established regimes and serve as validation rather than evidence of new phenomenology. Table~\ref{tab:compare} summarizes the documented focus of closely related programs.

\begin{table}[t]
\centering
\caption{Purpose and method of related programs. ``GS'' = ground state, ``RT'' = real-time dynamics, ``ITP'' = imaginary-time propagation. Entries describe each code's documented focus, not an exhaustive feature list.}
\label{tab:compare}
\resizebox{\linewidth}{!}{%
\begin{tabular}{@{}llllll@{}}
\toprule
Program & Problem class & Dim. & GS method & Long-range kernel & Hardware \\
\midrule
Muruganandam--Adhikari~\cite{Muruganandam2009,Kumar2015,Loncar2016} & trapped GPE, dipolar variants & 1D--3D & ITP (split-step CN) & dipolar (variants) & CPU; OpenMP/CUDA variants \\
GPELab~\cite{Antoine2014} & stationary GPE, rotation, mixtures & 1D--3D & implicit gradient flow (BESP) & user-defined nonlocal (dipolar), periodic & CPU (Matlab) \\
BEC2HPC~\cite{Gaidamour2021,Gaidamour2026} & rotating GPE; GS, RT~\cite{Gaidamour2026} & 2D/3D & preconditioned CG & -- & CPU, MPI (C++) \\
GPUE~\cite{Schloss2018} & vortex dynamics, rotation & 1D--3D & ITP (split-operator) & -- & GPU (CUDA) \\
\textsc{bec3p}~\cite{Madarassy2013} & trapped self-gravitating BEC & 3D & RT + relaxation & Newton & CPU \\
PyUltraLight~\cite{Edwards2018} & fuzzy dark matter & 3D & RT only & Newton (periodic box) & CPU \\
GAMER-2 $\psi$DM~\cite{Schive2018} & fuzzy dark matter, AMR & 3D & RT only & Newton & GPU \\
\becgpp & trapped/free, rotating, long-range & 2D/3D/q2D & preconditioned CG & Newton, $-\ln r$, quasi-2D & GPU/CPU \\
\bottomrule
\end{tabular}}
\end{table}

Section~\ref{sec:model} states the functional and the map from parameters to physical regimes. Section~\ref{sec:methods} describes the discretization, the free-space kernels, and the minimizer. Section~\ref{sec:verify} reports the validation gate and the convergence study. Section~\ref{sec:results} gives the illustrative runs, Section~\ref{sec:perf} the GPU performance, and Section~\ref{sec:software} the code structure and usage.

\section{Physical model}
\label{sec:model}

We use trap units: energies in $\hbar\omega_\perp$, lengths in $a_\perp=\sqrt{\hbar/m\omega_\perp}$, and time in $\omega_\perp^{-1}$. The position is $\vr\in\mathbb R^{d}$ ($d=2,3$) with $r=|\vr|$; $\dd\vr$ is the Lebesgue measure on $\mathbb R^d$ (in Cartesian coordinates $\dd\vr=\dd^d r$), and an unadorned $\int$ denotes $\int_{\mathbb R^d}\dd\vr$. The order parameter $\psi:\mathbb R^d\to\mathbb C$ is normalized to unit mass, $\int|\psi|^2=1$, and $\rho=|\psi|^2$ is the density. The condensate minimizes the energy functional
\begin{align}
E[\psi] =\int_{\mathbb R^d} \dd\vr\, \Big[ &\tfrac12|\nabla\psi|^2 + V_s(r)\rho
 - \Omega\,\psi^{*}\Lz\psi \Big] \nonumber\\
 &+ \frac{\beta_2}{2}\!\int\!\rho^2
 + \frac{\beta_3}{3}\!\int\!\rho^3
 - \frac{\GC}{2}\!\iint_{\mathbb R^d\times\mathbb R^d}\!\! \rho(\vr)\,K(|\vr-\vr'|)\,\rho(\vr')\,\dd\vr\,\dd\vr',
\label{eq:E}
\end{align}
subject to $\int|\psi|^2=1$, with $x,y$ the first two Cartesian components of $\vr$ and the angular-momentum operator $\Lz=-\ii(x\partial_y-y\partial_x)$ (rotation about the $z$ axis at rate $\Omega\ge0$, measured in units of $\omega_\perp$), and $s\ge0$ the trap exponent. Here $\beta_2$ and $\beta_3$ are the dimensionless two- and three-body contact couplings, $\GC\ge0$ is the long-range coupling strength, $K(\cdot)$ is the (user-selected) interaction kernel, and $*$ denotes spatial convolution, $(K*\rho)(\vr)=\int_{\mathbb R^d}K(|\vr-\vr'|)\,\rho(\vr')\,\dd\vr'$. The stationary condition $\delta E/\delta\psi^{*}=\mu\psi$ gives the Gross--Pitaevskii--Poisson equation
\begin{equation}
\mu\psi = \Big[-\tfrac12\nabla^2 + V_s(r) - \Omega\Lz + \beta_2|\psi|^2 + \beta_3|\psi|^4 + \Phi[\rho]\Big]\psi,
\qquad \Phi[\rho]=-\GC\,(K*\rho).
\label{eq:GPP}
\end{equation}
For the positive Newton and quasi-two-dimensional kernels, $\Phi\le0$ when $\GC\ge0$. For the logarithmic kernel we use $K(r)=-\ln(r/r_0)$ with reference length $r_0=1$ in code units. Changing $r_0$ shifts $E$ and $\mu$ by constants at fixed mass and leaves the force and stationary density unchanged; the sign of the logarithmic potential alone is therefore not an attraction criterion. Here $V_s(r)=c\,r^s$ for $s>0$ and $V_0(r)=0$ for the untrapped problem; $s=0$ therefore adds no constant energy offset. The coefficient $c$ is \texttt{trap\_coeff}, normally $1/2$; the quartic showcase uses $c=1/4$.
The chemical potential follows from Eq.~\eqref{eq:E} as
\begin{equation}
\mu = E + E_{\rm c} + 2E_{3} + E_{\rm g},
\label{eq:mu}
\end{equation}
with $E_{\rm c}=\tfrac{\beta_2}{2}\!\int|\psi|^4$, $E_{3}=\tfrac{\beta_3}{3}\!\int|\psi|^6$, and $E_{\rm g}$ the long-range energy [last term of Eq.~\eqref{eq:E}]; it follows from $\mu=\langle\psi|H_{\rm GP}|\psi\rangle$, in which the nonlinear and long-range terms are counted with the weights $2$, $3$ and $2$ relative to their contributions to $E$.

\paragraph{Regime map.}
Table~\ref{tab:modes} lists the parameter choices that reproduce each physical setting. The trap exponent interpolates from harmonic ($s=2$) to quartic ($s=4$) and, with $s=0$, to the untrapped problem: a self-gravitating star when $\GC>0$, or a free cubic--quintic droplet. The sign of $\beta_2$ selects a repulsive gas ($\beta_2>0$) or, together with $\beta_3>0$, a self-bound cubic--quintic droplet. The kernel selects the long-range physics. A continuum ground state requires an energy bounded below and adequate confinement or self-binding. Rotation restricts this. In the rotating frame the trap is offset by the centrifugal term $-\tfrac12\Omega^2(x^2+y^2)$: a fixed wave packet displaced to a distance $R_0$ in the rotation plane and boosted to the co-rotating velocity $\Omega R_0$ has a centrifugal contribution $-\tfrac12\Omega^2R_0^2$ and leading trap contribution $c\,R_0^s$ as $R_0\to\infty$. The internal kinetic, contact and long-range energies are unchanged by the displacement and boost after completing the kinetic--rotation square; at $s=2$ the remaining trap contribution is independent of $R_0$. The functional is therefore unbounded below for $\Omega\neq0$ whenever $s<2$, in particular in the untrapped case $s=0$, and for $\Omega^2>2c$ when $s=2$ ($|\Omega|>1$ in the harmonic trap); placing such a problem in a finite numerical box does not make it confining. The untrapped rows of Table~\ref{tab:modes} accordingly have $\Omega=0$, and the code warns when a configuration falls outside this range. The accepted parameter range of the API is broader than the regimes with a continuum ground state; box, grid, seed and residual checks are needed for each physical use.

\begin{table}[t]
\centering
\caption{Parameter map. Each row is a run-time configuration of the single functional~\eqref{eq:E}. Where two trap exponents are listed, the rotation entry reads ($s=0$)\,/\,($s=2$): rotation requires confinement (see text).}
\label{tab:modes}
\begin{tabular}{@{}lccccll@{}}
\toprule
Regime & $d$ & $s$ & $\beta_2$ & $\beta_3$ & kernel $K$ & $\Omega$ \\
\midrule
Trapped repulsive BEC        & 2/3 & 2 & $+$ & 0   & none        & $0$--$1$ \\
Anharmonic trap              & 2/3 & 4 & $+$ & 0   & none        & $0$--$1$ \\
Cubic--quintic droplet       & 2/3 & 0/2 & $-$ & $+$ & none        & $0$\,/\,$0$--$1$ \\
Self-gravitating BEC / boson star & 3 & 0/2 & $\ge0$ & 0 & $1/r$     & $0$\,/\,$0$--$1$ \\
2D Poisson model             & 2   & 0/2 & $+$ & 0 & $-\ln r$    & $0$\,/\,$0$--$1$ \\
Pancake self-gravity         & q2D & 0/2 & $+$ & 0 & $K_{\rm eff}(l_z)$, $1/r$ & $0$\,/\,$0$--$1$ \\
\bottomrule
\end{tabular}
\end{table}

\paragraph{Planar $1/r$ kernel in two dimensions.}
The Green function of the two-dimensional Laplacian is $-\ln r$, and that is the kernel of a genuinely planar Poisson problem. The $1/r$ option in two dimensions is a different object: the in-plane reduction of the three-dimensional Newtonian interaction for a strongly oblate (pancake) cloud. Writing the density as a frozen axial profile, $\rho(\vr)=n(\vr_\perp)\,\chi(z)$ with in-plane density $n$, in-plane coordinate $\vr_\perp=(x,y)$, axial profile $\chi$ normalized by $\int_{\mathbb R}\chi(z)\,\dd z=1$, and dimensionless axial width $l_z$, the attractive three-dimensional interaction energy $-\tfrac{\GC}{2}\!\iint_{\mathbb R^3\times\mathbb R^3} \rho(\vr)\,\rho(\vr')/|\vr-\vr'|\,\dd\vr\,\dd\vr'$ reduces to a planar double integral with the effective kernel
\begin{equation}
K_{\rm eff}(u) = \iint_{\mathbb R\times\mathbb R} \frac{\chi(z)\,\chi(z')}{\sqrt{u^2+(z-z')^2}}\,\dd z\,\dd z',
\qquad u=|\vr_\perp-\vr_\perp'| ,
\label{eq:proj}
\end{equation}
which crosses over from a logarithmic behaviour, $K_{\rm eff}(u)\simeq\frac{2}{\sqrt{2\pi}\,l_z}\ln(l_z/u)$, at $u\lesssim l_z$ to the bare tail $K_{\rm eff}(u)\to 1/u$ for $u\gg l_z$ [Eq.~\eqref{eq:q2d-real} below]. In Fourier space, $\widehat{1/r}=2\pi/|k|$ in two dimensions, so $\Phi=-2\pi\GC\,(-\nabla^2)^{-1/2}\rho$ involves the inverse \emph{half}-Laplacian, whereas the planar Poisson kernel $-\ln r$ inverts the full Laplacian. The thin-disc interaction therefore has a different size dependence from the planar Poisson model. For $\beta_2>0$, $\beta_3=0$ and $\GC>0$, a coarse-grained lowest-Landau-level balance at critical harmonic rotation has a contact contribution proportional to $\beta_2/R^2$ and an attractive contribution proportional to $-\GC/R$. Minimizing this interaction estimate predicts $R\propto\beta_2/\GC=1/\gamma$, with $\gamma=\GC/\beta_2$~\cite{Kain2010}. This explains a possible binding mechanism within that approximation; it is not an existence or no-collapse statement for every contact coupling or for clouds outside the lowest-Landau-level regime. The solver itself is not restricted to that level. The finite-thickness kernel derived next connects this thin-disc limit to a frozen-axial three-dimensional model.

\paragraph{Quasi-two-dimensional reduction.}
The $1/r$ kernel in two dimensions is made precise by the quasi-two-dimensional factorization of a strongly oblate (pancake) condensate~\cite{Salasnich2002,BaoCai2013,Fischer2006}. When the axial excitation gap $\hbar\omega_z$ greatly exceeds the transverse and interaction energy scales, the axial motion can be approximated by the harmonic-oscillator ground state and the three-dimensional order parameter factorizes as the product of a two-dimensional wavefunction and a Gaussian,
\begin{equation}
\Psi(\vr)=\psi(\vr_\perp)\,\phi(z),\qquad
\phi(z)=(\pi l_z^2)^{-1/4}\,e^{-z^2/2l_z^2},\quad
l_z=\frac{a_z}{a_\perp},\qquad a_z=\sqrt{\frac{\hbar}{m\omega_z}},
\label{eq:q2d-ansatz}
\end{equation}
where $\omega_z$ is the axial trap frequency, $a_z$ its physical oscillator length, and $z$ and $l_z$ in the functional are measured in the common unit $a_\perp$. The profile obeys $\int_{\mathbb R}|\phi|^2\,\dd z=1$. Because $\Lz$ acts only in the plane and $\phi$ carries no axial angular momentum, the rotation term separates; the validity of the reduction still requires axial excitations to remain negligible. Integrating the three-dimensional energy over $z$ adds a constant axial zero-point energy, $\tfrac12\hbar\omega_z$ in physical units, and multiplies the two-body coupling by $\int|\phi|^4\,\dd z=(\sqrt{2\pi}\,l_z)^{-1}$. Thus $\beta_2^{\rm(q2D)}=\beta_2^{\rm(3D)}/(\sqrt{2\pi}\,l_z)$ [Eq.~\eqref{eq:beta2}]. If a three-dimensional quintic interaction is reduced with the same ansatz, $\int|\phi|^6\,\dd z=(\pi\sqrt3\,l_z^2)^{-1}$ gives $\beta_3^{\rm(q2D)}=\beta_3^{\rm(3D)}/(\pi\sqrt3\,l_z^2)$; a phenomenological planar $\beta_3$ may instead be specified directly. The long-range term becomes Eq.~\eqref{eq:proj} with $\chi=|\phi|^2$, a Gaussian of variance $l_z^2/2$. Its two-dimensional Fourier transform is
\begin{equation}
\widehat{K}_{\rm eff}(k)=\frac{2\pi}{k}\,e^{k^2 l_z^2/2}\,\operatorname{erfc}\!\Big(\frac{k\,l_z}{\sqrt2}\Big),
\qquad k=|\mathbf k_\perp|,
\label{eq:q2d-form}
\end{equation}
with $\operatorname{erfc}$ the complementary error function. Equation~\eqref{eq:q2d-form} interpolates between the two planar kernels the code provides: for $k\,l_z\to0$ (in-plane scales $u\gg l_z$) it reduces to $\widehat{K}_{\rm eff}\to 2\pi/k=\widehat{1/r}$, the planar $1/r$ kernel, whereas for $k\,l_z\to\infty$ (scales $u\lesssim l_z$) it softens to $\widehat{K}_{\rm eff}\sim 2\sqrt{2\pi}\,/(l_z k^2)$, the logarithmic short-distance behaviour. In the strict pancake limit $l_z\to0$ at fixed in-plane scale, $\widehat{K}_{\rm eff}(k)\to 2\pi/k$ for every $k$: the two-dimensional $1/r$ kernel is precisely the thin-disc limit of the reduced three-dimensional Newton interaction, obtained by the same $z$-integration of the Gaussian ansatz~\eqref{eq:q2d-ansatz} that produces $\beta_2^{\rm(q2D)}$. For finite $l_z$ the average over the axial separation, a Gaussian of variance $l_z^2$, can be done in closed form in real space,
\begin{equation}
K_{\rm eff}(u)=\frac{1}{\sqrt{2\pi}\,l_z}\,e^{u^2/4l_z^2}\,K_0\!\Big(\frac{u^2}{4l_z^2}\Big),
\label{eq:q2d-real}
\end{equation}
with $K_0$ the modified Bessel function; it behaves as $1/u$ for $u\gg l_z$ and as $\frac{2}{\sqrt{2\pi}\,l_z}[-\ln u+\ln(2\sqrt2\,l_z)-\gamma_{\rm E}/2]$ for $u\ll l_z$, with $\gamma_{\rm E}$ Euler's constant. The code implements Eq.~\eqref{eq:q2d-real} as the kernel \texttt{q2d} (selected automatically for \texttt{dimension="quasi2D"} with $l_z>0$); $l_z=0$ selects the thin-disc $1/r$. Relaxing the frozen Gaussian to a self-consistent axial width is left for future work.

\section{Numerical method}
\label{sec:methods}

The solver computes stationary states by direct minimization of the energy functional~\eqref{eq:E} on the manifold of unit-norm wavefunctions. This section states each component in turn: the grid and spectral operators (\ref{ssec:disc}), the energy gradient and its projection onto the manifold (\ref{ssec:grad}), the adaptive Sobolev preconditioner (\ref{ssec:pre}), the conjugate-gradient direction (\ref{ssec:cg}), the Barzilai--Borwein/Armijo line search (\ref{ssec:ls}), the free-space treatment of the long-range term (\ref{ssec:kernel}), the seeding strategy (\ref{ssec:seed}), and the stopping criteria (\ref{ssec:stop}). The design follows the direct-minimization tradition for the Gross--Pitaevskii energy, namely normalized gradient flow~\cite{BaoDu2004}, Sobolev-gradient descent~\cite{GarciaRipoll2001,Danaila2010}, and preconditioned nonlinear conjugate gradient~\cite{AntoineLevitt2017} (see~\cite{Antoine2013} for a review), rather than the real-time propagation used in \textsc{bec3p}~\cite{Madarassy2013}.

\subsection{Grid, operators and quadrature}
\label{ssec:disc}
The condensate is sampled on a uniform Cartesian grid of $N$ points per side on $[-L,L)^d$, $d\in\{2,3\}$, with spacing $\Delta x = 2L/N$ (sizes with small prime factors, e.g.\ $96$, $160$, $384$, keep the FFTs fast) and cell volume $\dd V=(\Delta x)^d$. The grid contains the coordinate arrays, squared radius $r^2$, trap $V=c\,r^{s}$ for $s>0$ ($V=0$ for $s=0$), and FFT wavenumbers $k$. The differential operators act on the periodic Fourier interpolant in this finite box; interpreting the state as an isolated continuum cloud additionally requires negligible boundary density and convergence as the box is enlarged. Integrals are approximated by grid sums,
\begin{equation}
\int_{\mathbb R^d} f(\vr)\,\dd\vr \;\approx\; \sum_i f(\vr_i)\,\dd V ,
\qquad \|\psi\|_h^2=\sum_i|\psi_i|^2\,\dd V ,
\end{equation}
and the normalization $\|\psi\|_h=1$ is restored after every update by rescaling (projection onto the discrete unit sphere). Inner products below use the same quadrature in the implementation.

The kinetic and angular-momentum operators are evaluated spectrally~\cite{BaoJaksch2003}: with $\hat\psi=\mathrm{FFT}(\psi)$,
\begin{equation}
-\tfrac12\nabla^2\psi = \mathrm{IFFT}\!\left(\tfrac12 k^2\hat\psi\right),\qquad
\Lz\psi = x\,\mathrm{IFFT}(k_y\hat\psi) - y\,\mathrm{IFFT}(k_x\hat\psi),
\end{equation}
where the factor $-\ii$ of $\Lz=-\ii(x\partial_y-y\partial_x)$ cancels the factor $\ii$ of the spectral derivative $\partial_y\psi=\mathrm{IFFT}(\ii k_y\hat\psi)$.
The spectral evaluation is useful at fast rotation because the combined kinetic-plus-harmonic-trap and rotation terms form the nearly degenerate Landau-level structure. It avoids finite-difference derivative errors in that cancellation for a resolved state, but does not remove finite-box or nonlocal quadrature errors. In particular, spectral differentiation does not make the full long-range discretization spectrally convergent: the cell-averaged convolution used here is a second-order spatial approximation (Sec.~\ref{ssec:kernel}).

\subsection{Energy gradient on the unit-sphere manifold}
\label{ssec:grad}
Collect the operator acting on $\psi$ in Eq.~\eqref{eq:GPP} as the mean-field Hamiltonian
\begin{equation}
H_{\rm GP}[\psi]\,\psi = \Big[-\tfrac12\nabla^2 + V + \beta_2|\psi|^2 + \beta_3|\psi|^4 + \Phi[\rho] - \Omega\Lz\Big]\psi ,
\qquad \Phi[\rho]=-\GC\,(K*\rho),
\end{equation}
which is what the code evaluates in \texttt{apply\_H}. Throughout, $\langle f|g\rangle=\int_{\mathbb R^d} f^{*}g\,\dd\vr$ denotes the $L^2$ inner product (so $\|\psi\|^2=\langle\psi|\psi\rangle$). Subtracting the normalization multiplier from the Wirtinger derivative of $E$ gives the tangent gradient
\begin{equation}
g \;=\; H_{\rm GP}\psi - \mu\psi ,
\qquad \mu=\langle\psi|H_{\rm GP}|\psi\rangle ,
\end{equation}
with $\mu$ the normalization multiplier, i.e.\ the chemical potential of Eq.~\eqref{eq:mu}. In complex coordinates the real tangent condition on the unit sphere is $\mathrm{Re}\langle\psi,v\rangle=0$. The energy is also invariant under a global phase, so the code uses the horizontal subspace $\langle\psi,v\rangle=0$, removing both the normal component and the irrelevant phase direction. For normalized $\psi$ its projection is
\begin{equation}
g_{\perp} = g - \psi\,\langle\psi|g\rangle ,
\label{eq:tangent}
\end{equation}
and every preconditioned gradient and subsequent search direction is projected the same way. The resulting direction is tangent to the norm constraint to first order; renormalization enforces it after a finite step.

\subsection{Adaptive Sobolev preconditioner}
\label{ssec:pre}
The Laplacian gives the energy gradient a wide range of response scales, making unpreconditioned descent increasingly restrictive on fine grids. A Sobolev preconditioner rescales its Fourier modes~\cite{GarciaRipoll2001,Danaila2010}. We use a kinetic shifted-Laplacian metric of the form studied in Refs.~\cite{AntoineLevitt2017,Gaidamour2021}, with the shift chosen here from a local stiffness estimate:
\begin{equation}
z = \mathrm{IFFT}\!\left(\frac{\hat g_{\perp}}{\tfrac12 k^2 + \sigma}\right),\qquad
\sigma = \operatorname*{median}_{\rho>0.05\,\rho_{\max}}\Big[\,V + 2\beta_2\rho + 3\beta_3\rho^2 + \Phi\,\Big],
\label{eq:precond}
\end{equation}
where the median is a heuristic local estimate of amplitude stiffness over the bulk, not the full nonlocal Hessian. The implementation replaces it by $\max(\sigma_{\min},\sigma)$, with default $\sigma_{\min}=\tfrac12$ (\texttt{precond\_shift\_min}), so that the metric remains positive definite when the attractive potential makes the median negative. This provides a bulk-dependent scale for the shifted Laplacian; it does not establish an optimal shift or a uniform convergence rate. The lower bound, step bounds, iteration budget and stopping tolerances are configurable, and their actual per-run values are retained in the reproducibility data. The direction is re-projected by Eq.~\eqref{eq:tangent} after applying the preconditioner.

\subsection{Conjugate-gradient direction}
\label{ssec:cg}
Preconditioned steepest descent is accelerated to a nonlinear conjugate gradient in the Polak--Ribi\`ere form~\cite{AntoineLevitt2017,NocedalWright2006}. With $z^{(k)}$ the preconditioned gradient~\eqref{eq:precond}, the search direction is
\begin{equation}
d^{(k+1)} = z^{(k+1)} + \beta_k\,d^{(k)},\qquad
\beta_k = \max\!\left(0,\ \frac{\mathrm{Re}\langle g^{(k+1)},\,g^{(k+1)}-g^{(k)}\rangle}{\langle g^{(k)},g^{(k)}\rangle}\right),
\label{eq:beta_pr}
\end{equation}
truncated to $\beta_k\ge0$ and re-projected onto the tangent space. The direction is reset to the plain preconditioned gradient ($\beta_k=0$) every $30$ steps, and whenever $d^{(k+1)}$ fails to be a descent direction, to clear stale curvature information. Equation~\eqref{eq:beta_pr} measures the gradient change in the plain $L^2$ inner product (\texttt{cg\_beta="pr"}). The standard preconditioned form~\cite{AntoineLevitt2017}
\begin{equation}
\beta_k=\max\!\left(0,\ \frac{\mathrm{Re}\langle z^{(k+1)},\,g^{(k+1)}-g^{(k)}\rangle}{\mathrm{Re}\langle z^{(k)},g^{(k)}\rangle}\right)
\label{eq:beta_pp}
\end{equation}
is selected by \texttt{cg\_beta} set to \texttt{pr\_precond} and is the default since version 1.2; \texttt{none} gives preconditioned steepest descent. Table~\ref{tab:pcg}, recorded with version 1.1 scripts that pin each coefficient (Table~\ref{tab:prov}), compares the three updates on the recorded cases. The two conjugate-gradient forms reach the same energy (to $10^{-8}$ relative) and cost the same within $10\%$ in the listed two-dimensional tests, where steepest descent is slower and does not converge the vortex lattice within $6\times10^{4}$ iterations. For the three-dimensional self-gravitating state the preconditioned form needs $134$ iterations instead of $748$, a $5.4\times$ shorter recorded solve. The same agreement is not a general guarantee that different seeds or direction updates reach the same minimum in every rotating problem.

\begin{table}[t]
\centering
\caption{Iterations and wall time (Tesla T4) to a relative residual of $10^{-6}$ for the three direction updates, from the same seed. 2D harmonic: $256^2$; 2D lattice: $384^2$; 3D: $128^3$. $^\dagger$Stopped at the iteration cap with residual $1.2\times10^{-4}$ and energy $9.7\times10^{-5}$ (relative) above the conjugate-gradient value; the target was not attained. $^{a}$Default in v1.0--1.1. $^{b}$Default since v1.2.}
\label{tab:pcg}
\begin{tabular}{@{}lrrrrrr@{}}
\toprule
 & \multicolumn{2}{c}{\texttt{pr}$^{a}$} & \multicolumn{2}{c}{\texttt{pr\_precond}$^{b}$} & \multicolumn{2}{c}{\texttt{none}} \\
Case & iter & s & iter & s & iter & s \\
\midrule
2D harmonic, $\beta_2=200$           & 179 & 0.6 & 199 & 0.6 & 300 & 0.9 \\
2D lattice, $\Omega=0.9$             & 9868 & 46.7 & 10399 & 49.4 & $60000^\dagger$ & $276^\dagger$ \\
3D self-gravitating, $\GC=20$        & 748 & 165.0 & 134 & 30.6 & 657 & 141.6 \\
\bottomrule
\end{tabular}
\end{table}

\subsection{Line search: Barzilai--Borwein trial step and Armijo backtracking}
\label{ssec:ls}
Along $d^{(k)}$ the code seeks a step $\alpha$ satisfying the Armijo sufficient-decrease condition~\cite{Armijo1966,NocedalWright2006}
\begin{equation}
E\!\big(\mathcal{N}[\psi-\alpha d]\big) \le E(\psi) - 2c_1\,\alpha\,\mathrm{Re}\langle g,d\rangle,
\qquad c_1=10^{-4},
\end{equation}
(the directional derivative of $E$ along $-d$ is $-2\,\mathrm{Re}\langle g,d\rangle$)
where $\mathcal N$ renormalizes its argument. The initial CG search has a configurable trial budget. If it fails, the solver clears the CG/BB history and searches again along the preconditioned gradient, backtracking to a minimum step of $10^{-12}$ (or the configured maximum step if smaller). Repeated failures after this safeguard are recorded as a line-search stall; this status alone does not identify a rounding floor. The trial step is initialized from the Barzilai--Borwein estimate~\cite{Barzilai1988}
\begin{equation}
\alpha_{\rm BB} = \frac{\langle s^{(k)},s^{(k)}\rangle}{\mathrm{Re}\langle s^{(k)},y^{(k)}\rangle},
\qquad s^{(k)}=\psi^{(k)}-\psi^{(k-1)},\quad y^{(k)}=g^{(k)}-g^{(k-1)},
\end{equation}
when its real curvature denominator is positive. It is blended with the previous step, $\alpha \leftarrow (1-\theta)\alpha + \theta\,\alpha_{\rm BB}$ with $\theta=\tfrac12$, and bounded by the configured step limits (default $\alpha_{\max}=3$, \texttt{step\_max}; the lower BB clamp is limited by $\alpha_{\max}$). The initial search budget is eight trials by default (\texttt{linesearch\_max}); the gradient-restart search may backtrack further to the step floor. The BB estimate is only a trial-step heuristic: actual acceptance and work are determined by the energy test and the number of backtracks.

\subsection{Free-space long-range potential}
\label{ssec:kernel}
The long-range term needs the convolution $K*\rho$ with open (free-space) boundary conditions, not the periodic lattice sum that a bare FFT returns. The code uses the classical zero-padding construction of Hockney and Eastwood~\cite{HockneyEastwood1988} (a spectrally truncated-kernel scheme such as Vico--Greengard--Ferrando~\cite{Vico2016} is an accuracy-improving alternative that is not used here): the density is embedded in a grid enlarged by a factor $\ge2$ per side, the kernel's FFT is formed once and cached, and the convolution is a pointwise product in Fourier space followed by an inverse transform restricted to the physical window (with a padding factor of two the sampled kernel covers every pair separation in the box, so the result is the exact aperiodic discrete convolution),
\begin{equation}
\Phi = -\GC\,(\Delta x)^{d}\,\mathrm{IFFT}\big(\hat K\,\hat\rho\big)\Big|_{\rm window}.
\end{equation}
To keep second-order accuracy near the $r\to0$ singularity the kernel is not point-sampled but averaged over each cell with a $4\times4$ ($4\times4\times4$ in 3D) Gauss--Legendre rule, and the singular self-cell is replaced by its exact average:
\begin{align}
K_{00}^{\,2D,\,1/r} &= \frac{4\,\mathrm{asinh}(1)}{\Delta x}, \qquad
K_{000}^{\,3D,\,1/r} = \frac{2.3800774}{\Delta x}, \nonumber\\
K_{00}^{\,2D,\,-\ln r} &= -\ln\Delta x+\tfrac32+\tfrac12\ln2-\tfrac{\pi}{4}.
\label{eq:selfterm}
\end{align}
{\sloppy The two-dimensional values are closed forms of $\Delta x^{-2}\!\int_{\rm cell}K\,\dd^2 r$ over a square cell, obtained by splitting the cell into eight right triangles in polar coordinates; the three-dimensional factor is the dimensionless integral $\int_{[-1/2,1/2]^3}\dd^3 u/|u|$ over a unit cube (the displayed value is rounded). For the quasi-two-dimensional kernel~\eqref{eq:q2d-real} the self-cell average is computed once per grid by the same triangle decomposition with a $48\times48$ Gauss--Legendre rule in $(\theta,t)$, $r=R(\theta)\,t^2$, which removes the logarithmic singularity. The implemented self-cell values agree with direct adaptive quadrature to at least ten digits.\par} In 3D a cruder self-cell estimate such as $4/\Delta x$ would overestimate the cube average by $68\%$ ($4/2.380=1.68$) and introduce a leading $O(\Delta x^{2})$ contribution to the potential error. Accurate self-cell integration removes that contribution; it does not remove the remaining second-order density/quadrature error. For the positive Newton and quasi-2D kernels, $\Phi=-\GC(K*\rho)\le0$ when $\GC>0$. The logarithmic kernel is different: its potential and energy can have either sign because $-\ln r$ implicitly selects the chosen length unit as reference. Changing that reference adds constants to the potential, chemical potential and energy, but leaves the force and normalized minimizer unchanged. All logarithmic comparisons here use the same reference convention.

\subsection{Seeding and multi-seed selection}
\label{ssec:seed}
The initial state is one of three seeds. \emph{Gaussian}: $\psi\propto e^{-r^2/2}$ with amplitude noise and, optionally, an integer phase winding. \emph{Thomas--Fermi}: the TF amplitude from the dispatcher of Sec.~\ref{sec:diag}, with amplitude and phase noise, which starts the descent close to the envelope for strongly interacting states. \emph{Triangular}: for rotating states, an Abrikosov triangular vortex array imprinted on the TF envelope, with vortices at in-plane positions $\vr_j$; writing the in-plane point as the complex coordinate $\zeta=x+\ii y$ (and $\zeta_j$ for each vortex), the phase is set to $\sum_j\arg(\zeta-\zeta_j)$ and the amplitude multiplied by $\tanh(|\vr-\vr_j|/\xi_{\rm s})$, with $\xi_{\rm s}=a_{\rm v}/4$ a quarter of the lattice spacing $a_{\rm v}=[2\pi/(\sqrt3\,\Omega)]^{1/2}$, to carve each core (the minimizer then relaxes the cores to the healing length). The triangular seed is used only for $|\Omega|\ge0.3$. Setting \texttt{nseeds}$>1$ cycles triangular, TF and Gaussian seeds and retains the lowest returned energy, together with its residual and stop flag. This can find lower-energy branches than a vortex-free start, but a finite seed set cannot exclude all metastable states.

\subsection{Stopping criteria and continuation}
\label{ssec:stop}
Two stopping criteria are recorded separately. The primary criterion is the relative residual
\begin{equation}
r_{\rm res}=\frac{\|(H_{\rm GP}-\mu)\psi\|}{\max(1,|\mu|)}
\end{equation}
below \texttt{res\_tol} ($10^{-4}$ by default). An alternative energy-plateau criterion monitors the relative energy change over \texttt{conv\_window} ($2000$ iterations by default) against \texttt{energy\_tol} ($10^{-9}$). A plateau is not a certificate that the residual tolerance has been met; every output includes the actual residual and the stop reason. Setting either tolerance to zero disables that criterion for fixed-iteration benchmarks. The iterate returned has the smallest residual encountered and its energy is evaluated explicitly, so it need not be the last, lowest-energy iterate.

At sufficiently small residuals the decrease in energy becomes difficult to resolve in floating point. However, failure of a finite-budget CG line search can also occur while a descent step remains available. Since version \becver\ the solver therefore restarts the direction and performs a deeper gradient backtrack before reporting repeated failure. In a $64^2$ rotating test ($\beta_2=100$, $\Omega=0.8$, $L=8$), the earlier line search stalled at a relative residual of $1.1\times10^{-5}$ although a gradient step still decreased the energy by $2.0\times10^{-10}$. The accompanying regression tests require the safeguarded solver to reach $10^{-6}$ in this case.

In a parameter sweep the solver is started, at each point, from up to two kinds of state and the lowest-energy result is kept (a variational choice; its convergence flag is reported): the previous point's converged state resampled onto the current grid (continuation), and \texttt{nseeds} fresh seeds cycled as in Sec.~\ref{ssec:seed}. Continuation alone can remain on a metastable branch, for instance a vortex-free state at fast rotation, and fresh seeds alone lose the warm start; the energies of all candidates are written to the output so that the branch selection can be audited.

\subsection{Algorithm and cost per iteration}
\label{ssec:algo}
Algorithm~\ref{alg:pcg} collects the preceding steps into the iteration actually run. Each pass evaluates the residual, rebuilds the adaptive metric, forms the Polak--Ribi\`ere direction, and takes a Barzilai--Borwein/Armijo step, re-projecting onto the unit sphere; the loop exits on the residual or the windowed-energy criterion of Sec.~\ref{ssec:stop}.

\begin{algorithm}[t]
\DontPrintSemicolon
\SetKwInOut{Input}{input}\SetKwInOut{Output}{output}
\Input{parameters $(d,s,\Omega,\beta_2,\beta_3,\GC,K)$; box/grid $(L,N)$; seed $\psi$; tolerance $\varepsilon$}
\Output{ground state $\psi$, chemical potential $\mu$, diagnostics}
$\psi \leftarrow \psi/\|\psi\|$;\ \ $g \leftarrow H_{\rm GP}\psi-\mu\psi$,\ \ $\mu=\langle\psi|H_{\rm GP}|\psi\rangle$\;
\While{not converged}{
  $\sigma \leftarrow \operatorname{median}_{\rm bulk}\!\big(V+2\beta_2\rho+3\beta_3\rho^2+\Phi\big)$\tcp*{shift}
  $z \leftarrow \Pi_\psi\big[(\tfrac12 k^2+\sigma)^{-1}g\big]$\tcp*{Eq.~\eqref{eq:precond}}
  $\beta \leftarrow \max\!\big(0,\ \langle z,g-g_{\rm old}\rangle/\langle z_{\rm old},g_{\rm old}\rangle\big)$\tcp*{Eq.~\eqref{eq:beta_pp}, reset every $30$}
  $d \leftarrow \Pi_\psi(z+\beta\,d)$\tcp*{Eq.~\eqref{eq:tangent}}
  $\alpha \leftarrow$ Barzilai--Borwein trial step (Sec.~\ref{ssec:ls}), clamped\;
  Backtrack on $E(\mathcal N[\psi-\alpha d])\le E(\psi)-2c_1\alpha\,\mathrm{Re}\langle g,d\rangle$\;
  If CG trials fail, reset the history and backtrack along $z$ to the step floor\;
  If both searches repeatedly fail, record a stall and exit\;
  $g_{\rm old}\leftarrow g$;\ $z_{\rm old}\leftarrow z$;\ $\psi \leftarrow \mathcal N[\psi-\alpha d]$;\ update $E,\Phi,g$\tcp*{reuse $\Phi$; keep best-residual $\psi$}
  stop if $r_{\rm res}<\varepsilon$ \textbf{or} windowed $\Delta E<\texttt{energy\_tol}$\;
}
\caption{Preconditioned conjugate-gradient minimization of the rotating GPP energy. $\Pi_\psi$ is the tangent projection and $\mathcal N$ the renormalization.}
\label{alg:pcg}
\end{algorithm}

Each iteration costs a bounded number of fast Fourier transforms per trial: those of the kinetic and $\Lz$ operators in $H_{\rm GP}$ and in the energy, the preconditioner solve, and, when a long-range term is present, one zero-padded convolution per trial energy of the line search (usually one per iteration). Since version 1.2 the potential $\Phi$ of the accepted trial state is reused for the residual and for the preconditioner shift, which in version 1.1 each recomputed it; this lowers the number of convolutions per iteration from about $3.7$ to $1.7$ for the recorded v1.2.0 implementation. The per-iteration work is therefore $O(N_{\rm tot}\log N_{\rm tot})$ with $N_{\rm tot}=N^{d}$, and the storage is $O(2^{d}N_{\rm tot})$, set by the zero-padded convolution grid, which is twice as large per side. This is the scaling measured in Sec.~\ref{sec:perf} and the reason the whole method maps efficiently onto a GPU.

\subsection{Diagnostics}
\label{sec:diag}
At convergence the code reports the energy components, the chemical potential $\mu$~\eqref{eq:mu}, and the angular momentum $\langle\Lz\rangle=\int_{\mathbb R^d}\psi^{*}\Lz\psi\,\dd\vr$. The mass-quantile radii $R_q$ ($q\in\{50,90,99\}\%$) are defined by $\int_{|\vr|\le R_q}\rho\,\dd\vr=q$ about the centre of mass; in three dimensions the oblateness is $(R_\perp^{\rm rms}/\sqrt2)/R_z^{\rm rms}$ with $R_\perp^{\rm rms}=\langle x^2+y^2\rangle^{1/2}$ and $R_z^{\rm rms}=\langle z^2\rangle^{1/2}$, normalized so that an isotropic sphere gives $1$. The vortex number $N_v$ counts $2\pi$ phase windings inside the cloud (in three dimensions on the $z=0$ midplane, where the vortex lines pierce it). The lowest-Landau-level weight is the projection
\begin{equation}
\wLLL=\sum_{m\ge0}\big|\langle\varphi_m|\psi\rangle\big|^2,\qquad
\varphi_m(\vr)\propto (x+\ii y)^m\,e^{-r^2/2},
\label{eq:wlll}
\end{equation}
onto the normalized single-particle LLL states $\varphi_m$ of the isotropic harmonic trap; it is computed only for rotating runs in that trap. Because $\wLLL$ is a projection and not a regime criterion (a smooth Thomas--Fermi envelope already has a sizeable overlap with the LLL), the code also reports the standard mean-field LLL parameter $\lambda_{\rm LLL}=\beta_2\rho_{\max}/(1+\Omega)$, the peak interaction energy in units of the gap $(1+\Omega)\hbar\omega_\perp$ to the next Landau level in the rotating frame ($2\hbar\omega_\perp$ at $\Omega=1$; the smaller spacing $(1-\Omega)$ separates states \emph{within} the LLL). The LLL description applies when $\lambda_{\rm LLL}\ll1$~\cite{Fetter2009,Cooper2008}. As an independent, discretization-sensitive check the code evaluates the $d$-dimensional virial (Derrick--Pohozaev) identity, obtained from the stationarity of $E$ under the dilation $\psi_\lambda(\vr)=\lambda^{-d/2}\psi(\vr/\lambda)$,
\begin{gather}
2E_{\rm kin} - s\,E_{\rm trap} + d\,E_{\rm c} + 2d\,E_{3} + T_{\rm lr} \approx 0,
\label{eq:virial}\\
T_{\rm lr}=\frac{\GC}{2}\iint\rho(\vr)\,\rho(\vr')\,u\,K'(u)\,\dd\vr\,\dd\vr',\qquad u=|\vr-\vr'|,\nonumber
\end{gather}
where $E_{\rm kin}=\tfrac12\!\int|\nabla\psi|^2\,\dd\vr$ is the kinetic energy, $E_{\rm trap}=\int V_s(r)\rho\,\dd\vr$ the trap energy, $E_{\rm c}=\tfrac{\beta_2}{2}\!\int\rho^2\,\dd\vr$ the contact energy, $E_{3}=\tfrac{\beta_3}{3}\!\int\rho^3\,\dd\vr$ the three-body energy and $E_{\rm g}$ the long-range energy [last term of Eq.~\eqref{eq:E}]; the rotation term is dilation invariant. For the homogeneous kernel $1/r$, $uK'=-K$ and $T_{\rm lr}=E_{\rm g}$; for $-\ln r$, $uK'=-1$ and $T_{\rm lr}=-\GC/2$ (unit mass), a constant rather than a multiple of $E_{\rm g}$ because the logarithm is not homogeneous; for the quasi-two-dimensional kernel, which carries the length $l_z$, $T_{\rm lr}$ is evaluated as one extra convolution with $W(u)=uK_{\rm eff}'(u)=2x\,e^{x}[K_0(x)-K_1(x)]/(\sqrt{2\pi}\,l_z)$, $x=u^2/4l_z^2$. The code reports the absolute left-hand side divided by $\max(1,D)$, with $D=|E_{\rm kin}|+|E_{\rm trap}|+|E_{\rm c}|+|E_3|+|E_{\rm g}|+|T_{\rm lr}|$. This diagnostic normalization is stated explicitly because it differs from weighting every term by its dilation coefficient.

\subsection{Thomas--Fermi reference}
\label{ssec:tf}
A Thomas--Fermi (TF) reference is available when local pressure can balance the trap or attraction. At $\Omega=0$ it neglects the amplitude quantum pressure $-\nabla^2\sqrt\rho/(2\sqrt\rho)$. For a rotating vortex lattice, obtaining a centrifugal effective potential additionally assumes a coarse-grained rigid-body velocity $\mathbf v\simeq\Omega\,\mathbf e_z\times\vr$: completing the kinetic--rotation square then gives the local balance
\begin{equation}
\mu = V_{\rm eff}(\vr) + \beta_2\rho + \beta_3\rho^2 + \Phi[\rho],
\qquad V_{\rm eff}=V_s(r)-\tfrac12\Omega^2(x^2+y^2),
\label{eq:tf-balance}
\end{equation}
where the centrifugal term acts in the rotation plane only, and $\rho\ge0$ vanishes where no non-negative solution exists. Dropping the entire Laplacian from the complex stationary equation alone would not justify this centrifugal term. For a vortex-free or few-vortex state, the rotating TF output is a configured envelope reference; its rigid-body assumption need not describe the actual velocity field. Given a background $w(\vr)=V_{\rm eff}+\Phi$, the physical root of Eq.~\eqref{eq:tf-balance} is
\begin{equation}
\rho(\vr)=\mathcal I_{\mu}[w]\equiv
\begin{cases}
\left[\dfrac{-\beta_2+\sqrt{\beta_2^2+4\beta_3(\mu-w)}}{2\beta_3}\right]_{+}, & \beta_3>0 \text{ and } \beta_2^2+4\beta_3(\mu-w)>0,\\[6pt]
\big[(\mu-w)/\beta_2\big]_{+}, & \beta_3=0,\ \beta_2>0,\\[2pt]
0, & \text{otherwise},
\end{cases}
\label{eq:tf-invert}
\end{equation}
For $\beta_2<0<\beta_3$, the first branch additionally requires $\mu-w\ge-3\beta_2^2/(16\beta_3)$; otherwise the vacuum is selected. Here $[x]_+=\max(x,0)$ denotes the positive part, and $\mu$ is fixed by the normalization $\int_{\mathbb R^d}\rho\,\dd\vr=1$. The dispatcher selects one of three regimes.

\emph{(i) Repulsive trapped gas} ($\Phi=0$, $\beta_2>0$, confining $V_{\rm eff}$). Here $w=V_{\rm eff}$ and $\rho=\mathcal I_\mu[V_{\rm eff}]$; for $\beta_3=0$ this is the inverted parabola $\rho=[(\mu-V_{\rm eff})/\beta_2]_+$, the classic TF profile.

\emph{(ii) Self-bound cubic--quintic droplet} ($\beta_2<0<\beta_3$). Here the repulsive $\beta_3|\psi|^4$ term is a phenomenological (cubic--quintic) stabilization of the attractive two-body interaction, not the full Lee--Huang--Yang beyond-mean-field correction; it reproduces the flat-top droplet at the mean-field level, which is the reference of interest here. The uniform bulk minimizes the energy per particle $\varepsilon(\rho)/\rho$ with $\varepsilon(\rho)=\tfrac{\beta_2}{2}\rho^2+\tfrac{\beta_3}{3}\rho^3$; $\dd(\varepsilon/\rho)/\dd\rho=0$ gives the flat-top (zero-pressure) density and its chemical potential
\begin{equation}
\rho_0=-\frac{3\beta_2}{4\beta_3},\qquad \mu=\beta_2\rho_0+\beta_3\rho_0^2 ,
\label{eq:flattop}
\end{equation}
and normalization of a uniform ball fixes the radius, $R=(\pi\rho_0)^{-1/2}$ in 2D and $R=\big(3/(4\pi\rho_0)\big)^{1/3}$ in 3D. The flat-top construction is used only when $V_{\rm eff}$ is constant. For a trapped attractive cubic--repulsive quintic gas, the dispatcher instead selects the liquid root only where $\mu-w\ge-3\beta_2^2/(16\beta_3)$, the liquid/vacuum coexistence value; below it the vacuum has lower grand potential. The density jumps at coexistence. On a finite collocation grid exact unit mass may then be unrepresentable: the code keeps the physical root and reports its mass error and convergence flag, rather than renormalizing it into a profile that violates Eq.~\eqref{eq:tf-balance}.

\emph{(iii) Nonlocal compressed TF} ($\GC\neq0$ with local repulsion). Equation~\eqref{eq:tf-balance} is nonlinear through $\Phi[\rho]=-\GC(K*\rho)$ and is solved by the fixed-point iteration $\rho^{(k+1)}=\mathcal I_{\mu^{(k)}}[V_{\rm eff}+\Phi[\rho^{(k)}]]$, with $\mu^{(k)}$ re-tuned each sweep (by bisection) to enforce $\int_{\mathbb R^d}\rho\,\dd\vr=1$; the compressed envelope and its $R_{90}$ follow at convergence. For the critically-rotating 2D $1/r$ case ($V_{\rm eff}=0$, $\beta_3=0$) the balance $\mu=\beta_2\rho+\Phi$ involves, through $\widehat{1/r}=2\pi/|k|$, the inverse half-Laplacian restricted to the support, and can formally be related to a fractional eigenproblem with the single parameter $\gamma=\GC/\beta_2$; the real-space fixed point solves it without inverting the restricted operator. When there is no local pressure to balance the attraction ($\beta_2\le0$, $\beta_3\le0$) the state is kinetic-pressure supported and no compressed-TF branch exists; the dispatcher then reports ``no TF reference'' rather than a spurious profile. The comparison in Sec.~\ref{sec:results} is an approximation whose pressure and, for rotation, coarse-graining assumptions must be checked; a missing or nonconverged TF reference is retained as such.

\section{Choice of units and physical scales}
\label{sec:units}

The code works throughout in dimensionless (``trap'') units, and, as in Ref.~\cite{Madarassy2013}, a physical problem is mapped in and its output mapped back out through a single choice of scales. We record both directions here so that a laboratory or an astrophysical problem can be run without ambiguity.

\paragraph{Trap units.}
For a harmonic reference trap of frequency $\omega_\perp$ we set $\hbar=m=\omega_\perp=1$, which fixes the length, time and energy units
\begin{equation}
[L]=a_\perp=\sqrt{\hbar/m\omega_\perp},\qquad [T]=\omega_\perp^{-1},\qquad [E]=\hbar\omega_\perp ,
\end{equation}
and the density unit $a_\perp^{-d}$. The dimensionless functional~\eqref{eq:E} is then Eq.~(1) of the standard cold-atom nondimensionalization~\cite{BaoCai2013,PethickSmith2008}. All energies, radii and chemical potentials in Secs.~\ref{sec:verify}--\ref{sec:perf} are in these units.

\paragraph{Contact couplings (cold-atom mapping).}
For $N$ atoms of mass $m$ and $s$-wave scattering length $a_s$, the dimensionless two-body coefficient is
\begin{equation}
\beta_2^{\rm(3D)}=\frac{4\pi N a_s}{a_\perp}
\quad\text{(3D)},\qquad
\beta_2^{\rm(q2D)}=\sqrt{8\pi}\,\frac{N a_s}{a_z}
\quad\text{(pancake / quasi-2D)},
\label{eq:beta2}
\end{equation}
where $a_z=\sqrt{\hbar/(m\omega_z)}$ is the physical axial oscillator length and $l_z=a_z/a_\perp$ is its dimensionless code value; the quasi-2D form follows from integrating out a frozen Gaussian along $z$~\cite{BaoCai2013}. The three-body coefficient $\beta_3$ enters as the coupling of the $|\psi|^6$ term and is fixed by the (species-dependent) three-body parameter or, for a self-bound cubic--quintic droplet, chosen together with $\beta_2$ so that the flat-top density $\rho_0=-3\beta_2/4\beta_3$ takes the desired value. When comparing to conventions that write the interaction energy as $\tfrac{G_2}{2}\!\int|\psi|^4\,\dd\vr+\tfrac{G_3}{3}\!\int|\psi|^6\,\dd\vr$, note $\beta_2=G_2$ and $\beta_3=G_3$ here (some droplet papers use $G_2=2\beta_2$, $G_3=2\beta_3$).

\paragraph{Long-range coupling.}
The dimensionless strength of a $1/r$ (Newtonian) self-interaction is
\begin{equation}
\GC=\frac{G m^2 N}{a_\perp\,\hbar\omega_\perp}
\label{eq:GC}
\end{equation}
for a trapped self-gravitating condensate of $N$ particles, with $G$ Newton's gravitational constant. Like $\beta_2$ in Eq.~\eqref{eq:beta2}, $\GC$ carries a single factor of $N$ because the functional~\eqref{eq:E} is the energy per particle of a wavefunction normalized to one. The same expression with $G$ replaced by the relevant coupling constant fixes any other $1/r$ interaction, and the $-\ln r$ kernel carries the 2D Green-function normalization $2\pi$ absorbed into $\GC$. For a pancake the same $\GC$ enters the quasi-two-dimensional kernel~\eqref{eq:q2d-real}, since the axial profile integrates to one, with the dimensionless width $l_z=a_z/a_\perp$ (regime \texttt{selfgrav\_pancake} of \texttt{sim\_params\_from\_physical}).

\paragraph{Restoring astrophysical units.}
For the untrapped self-gravitating star or halo ($s=0$, no external trap) there is no $\omega_\perp$ to set the scale. With $\hbar=m=1$ and an arbitrary length unit $a$, the functional~\eqref{eq:E} has $\GC=GMm^2a/\hbar^2$ ($M=Nm$) and energies per particle in units of $\hbar^2/ma^2$. The natural choice is the Schr\"odinger--Newton length
\begin{equation}
r_0=\frac{\hbar^2}{GMm^2},\qquad \epsilon_0=\frac{\hbar^2}{mr_0^2}=\frac{G^2M^2m^3}{\hbar^2},
\label{eq:astro}
\end{equation}
for which $\GC=1$; a run at any other $\GC$ is the same physical star in units $a=\GC\,r_0$, so that lengths scale as $r\,\GC$ and energies as $E/\GC^{2}$. This is the form in which Table~\ref{tab:sn} and Fig.~\ref{fig:mr} are reported, and it maps directly onto the dimensional results of Refs.~\cite{Chavanis2011,ChavanisDelfini2011}; for ultralight dark matter ($m\sim10^{-22}\,\mathrm{eV}/c^2$, $M\sim10^{9}M_\odot$) $r_0$ is of order $10^{2}\,\mathrm{pc}$~\cite{Hui2017}. Because $\GC$ can be many orders of magnitude smaller than the contact term in trapped problems, the minimization is run in double precision throughout (Sec.~\ref{sec:perf}).

{\sloppy In the code these two directions are one call each: \texttt{sim\_params\_from\_physical} turns SI inputs into the dimensionless couplings a run needs, and \texttt{outputs\_to\_physical} maps the results back, without touching the solver:\par}
\begin{lstlisting}
from becgpp import sim_params_from_physical, outputs_to_physical
from becgpp import default_cfg, run

# SI inputs -> dimensionless couplings (3D contact BEC: m, omega_perp, N, a_s)
p   = sim_params_from_physical("bec3d", m=1.44e-25, omega_perp=2*3.1416*20,
                               N=1e4, a_s=5.0e-9)
cfg = default_cfg(mode="single", dimension=p["dimension"],
                  beta2=p["beta2"], G_C=p["G_C"])
diag = run(cfg)

# dimensionless outputs -> SI (energy in J, radius in m)
si = outputs_to_physical(p["scales"], E=diag["E"], R=diag["R90"])
\end{lstlisting}

\section{Verification and convergence}
\label{sec:verify}

\subsection{Software versions behind the reported data}
\label{ssec:prov}
The data in this article were produced during the development of the program; Table~\ref{tab:prov} states which version produced each table and figure. Between version 1.1.0 and version \becver\ the discretized energy functional, the kernels with their self-cell averages and the ground-state diagnostics are unchanged, apart from a large-distance expansion in the quasi-two-dimensional virial kernel. The changes concern the line search and its stall handling (Sec.~\ref{ssec:ls}), the default direction update (Sec.~\ref{ssec:cg}), the reuse of $\Phi$ (Sec.~\ref{ssec:algo}), continuation resampling in sweeps, the Thomas--Fermi reference of the trapped cubic--quintic gas, input validation, and, in \becver\ itself, the recentring of translation-invariant states after convergence (a shift by whole grid cells, which is an exact symmetry of the discrete energy); the program's change log lists them. The extended CUDA comparisons were produced with the release candidate \becrc, whose numerical modules coincide with \becver\ except for that recentring. It acts only on untrapped, non-rotating configurations without a long-range term; among the \becrc\ data this is the free cubic--quintic case of Table~\ref{tab:candidate}, whose energy it leaves unchanged. Converged states and energies recorded with version 1.1 are therefore states of the same discrete problem, whereas iteration counts and timings belong to the version that recorded them. Earlier version-1.0 outputs are retained in the historical archive but are not used for the present release validation or merged with the new refinement series. The source-pinned version-\becver\ CUDA regression and trapped-3D study described below supply the release-specific evidence. Each entry of Table~\ref{tab:prov} is backed by its configuration and raw output in the reproducibility data.

\begin{table}[t]
\centering
\caption{Version of \becgpp\ behind each table and figure. Version \becrc\ is the release candidate of \becver\ (see text).}
\label{tab:prov}
\resizebox{\linewidth}{!}{%
\begin{tabular}{@{}lll@{}}
\toprule
Data & Version & Content \\
\midrule
Table~\ref{tab:validation}, Fig.~\ref{fig:conv}, kernel virial tests (Sec.~\ref{sec:verify}) & 1.1.0 & analytic gate, kernel order \\
Table~\ref{tab:pcg} & 1.1.0 & direction updates (each pinned) \\
Table~\ref{tab:ablation} & \becver & controlled CPU shift/step study \\
Tables~\ref{tab:conv}, \ref{tab:refine-controls}; Fig.~\ref{fig:trapped-refinement} & \becver & trapped-3D refinement and controls \\
Table~\ref{tab:sn}, Fig.~\ref{fig:mr}; imaginary-time agreement (Sec.~\ref{ssec:refs}) & 1.1.0 & reference limits \\
Table~\ref{tab:candidate} (Sec.~\ref{ssec:candidate}) & \becrc & independent verification \\
Table~\ref{tab:singles}; Figs.~\ref{fig:tf}, \ref{fig:lattice}(a,b), \ref{fig:boson}(a,b), \ref{fig:rotating3d} & \becrc & showcase states \\
Figs.~\ref{fig:lattice}(c,d), \ref{fig:gcsweep}, \ref{fig:cq} & 1.1.0 & parameter sweeps \\
Tables~\ref{tab:cpugpu}, \ref{tab:itp}; Figs.~\ref{fig:cpugpu}, \ref{fig:itp} & \becrc & performance \\
Table~\ref{tab:bench}, Fig.~\ref{fig:perf} & 1.1.0 & large-grid scaling \\
\bottomrule
\end{tabular}}
\end{table}

\subsection{Analytic gate}
Before any production run the code checks every free-space kernel and the Landau-level algebra against closed forms. For a Gaussian density $\rho=e^{-r^2/a^2}/(\pi a^2)$ in the plane the long-range energy and central potential are known exactly for all three kernels:
\begin{equation}
\begin{array}{lll}
K=1/r: & \Phi(0)=-\GC\sqrt{\pi}/a, & E_{\rm g}=-\GC\sqrt{\pi/8}/a,\\[2pt]
K=-\ln r: & \Phi(0)=\GC(\ln a-\tfrac12\gamma_{\rm E}), & E_{\rm g}=\tfrac12\GC\big(\ln\sqrt2a-\tfrac12\gamma_{\rm E}\big),\\[2pt]
K=K_{\rm eff}: & \Phi(0)=-\dfrac{2\GC}{\sqrt{\pi}\,a}\,F\Big(\dfrac{\sqrt2\,l_z}{a}\Big), & E_{\rm g}=-\dfrac{\GC}{\sqrt{2\pi}\,a}\,F\Big(\dfrac{l_z}{a}\Big),
\end{array}
\label{eq:gate}
\end{equation}
with $F(t)=\arccos t/\sqrt{1-t^2}$ for $t<1$ and $\mathrm{arccosh}\,t/\sqrt{t^2-1}$ for $t>1$ (the last line is the three-dimensional potential of an axisymmetric Gaussian, since $K_{\rm eff}$ is the Newton kernel averaged over the axial profile); in 3D, $\Phi(0)=-2\GC/(\sqrt\pi\,\sigma)$ for $\rho\propto e^{-r^2/\sigma^2}$. The single-particle LLL states $\psi_m\propto (x+\ii y)^m e^{-r^2/2}$ have $\langle\Lz\rangle=m$, $\langle r^2\rangle=m+1$ and kinetic-plus-trap energy $m+1$, so that their energy in the frame rotating at $\Omega=1$ is $E=1$ for every $m$; this tests the spectral kinetic and $\Lz$ operators. Table~\ref{tab:validation} collects the relative errors from the shipped gate at $N=512$ in 2D and $N=96$ in 3D. The kernel errors fall as the Gaussian is better resolved (larger $a$), and the LLL identities hold to machine precision. The gate also checks the bookkeeping of the flat-top Thomas--Fermi branch (the dispatcher returns $\rho_0=-3\beta_2/4\beta_3$ and its $\mu$); this is a consistency check of the extractor, not a test of the solver, and is therefore not listed.

\begin{table}[t]
\centering
\caption{Validation gate (relative errors against Eq.~\eqref{eq:gate}); 2D at $N=512$ on $[-12,12]^2$, 3D at $N=96$ on $[-8,8]^3$. The kernel errors are set by the resolution of the test Gaussian and fall at second order (Fig.~\ref{fig:conv}); the LLL identities hold to machine precision. $^{\ast}\max(|E-1|,|\langle\Lz\rangle-m|,|\langle r^2\rangle-m-1|)$, with $E$ evaluated at $\Omega=1$. }
\label{tab:validation}
\begin{tabular}{@{}lll@{}}
\toprule
Test & Quantity & Rel.\ error \\
\midrule
2D $1/r$, $a=0.5$ & $E_{\rm g}$ / $\Phi(0)$ & $3.5\times10^{-4}$ / $6.8\times10^{-4}$ \\
2D $1/r$, $a=1.0$ & $E_{\rm g}$ / $\Phi(0)$ & $9.1\times10^{-5}$ / $1.8\times10^{-4}$ \\
2D $1/r$, $a=2.0$ & $E_{\rm g}$ / $\Phi(0)$ & $2.3\times10^{-5}$ / $4.6\times10^{-5}$ \\
2D $-\ln r$, $a=0.5$ & $E_{\rm g}$ / $\Phi(0)$ & $5.8\times10^{-4}$ / $7.4\times10^{-4}$ \\
2D $-\ln r$, $a=2.0$ & $E_{\rm g}$ / $\Phi(0)$ & $3.1\times10^{-5}$ / $1.1\times10^{-4}$ \\
2D $-\ln r$, $a=3.0$ & $E_{\rm g}$ / $\Phi(0)$ & $8.7\times10^{-6}$ / $2.5\times10^{-5}$ \\
q2D, $l_z=0.25$, $a=1$ & $E_{\rm g}$ / $\Phi(0)$ & $8.0\times10^{-5}$ / $1.5\times10^{-4}$ \\
q2D, $l_z=0.25$, $a=2$ & $E_{\rm g}$ / $\Phi(0)$ & $2.1\times10^{-5}$ / $4.1\times10^{-5}$ \\
q2D, $l_z=1.0$, $a=1$ & $E_{\rm g}$ / $\Phi(0)$ & $6.1\times10^{-5}$ / $1.1\times10^{-4}$ \\
q2D, $l_z=1.0$, $a=2$ & $E_{\rm g}$ / $\Phi(0)$ & $1.8\times10^{-5}$ / $3.3\times10^{-5}$ \\
3D $1/r$, $\sigma=1.0$ & $\Phi(0)$ & $2.3\times10^{-3}$ \\
3D $1/r$, $\sigma=1.5$ & $\Phi(0)$ & $1.0\times10^{-3}$ \\
2D LLL, $m=0,1,10,30$ & identities$^{\ast}$ & $\le4\times10^{-15}$ \\
\bottomrule
\end{tabular}
\end{table}

\paragraph{Virial identity for the non-homogeneous kernels.}
For the $-\ln r$ and quasi-two-dimensional kernels the virial term of Eq.~\eqref{eq:virial} is not proportional to $E_{\rm g}$, and the identity therefore tests the kernel implementation independently of the gate. In a harmonic trap ($\beta_2=100$, $N=256$, $L=10$) the $-\ln r$ ground states give virial residuals of $2.3\times10^{-5}$, $4.9\times10^{-5}$ and $8.8\times10^{-5}$ for $\GC=2,5,10$; the homogeneous form $p\,E_{\rm g}$ with $p=0$ would give $0.21$, $0.44$ and $0.71$ for the same states. For the quasi-two-dimensional kernel at $\GC=10$ ($N=384$), in a run that varies only the kernel width (a kernel test: a physical pancake requires $l_z\ll1$ and would also rescale $\beta_2\propto1/l_z$, Eq.~\eqref{eq:beta2}), the residual stays between $1.1\times10^{-5}$ and $2.5\times10^{-5}$ as $l_z$ decreases from $2$ to $0.05$, while the energy falls monotonically from $1.929$ towards the thin-disc value $0.552$ ($0.868$ at $l_z=0.25$, $0.623$ at $l_z=0.05$): the finite axial width softens the in-plane attraction, and the thin-disc limit is approached slowly, as the logarithmic short-distance form of Eq.~\eqref{eq:q2d-real} implies.

\subsection{Grid convergence}
\label{ssec:refinement}
\begin{figure}[t]
\centering
\includegraphics[width=0.62\linewidth]{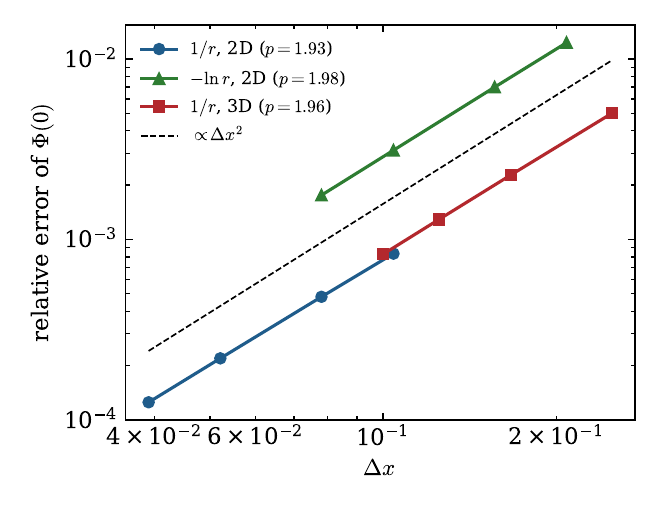}
\caption{Kernel-order gate: relative error of the free-space potential $\Phi(0)$ of an analytic Gaussian versus spacing $\Delta x$ for $1/r$ in 2D and 3D and $-\ln r$ in 2D. The fitted orders $1.93$, $1.98$ and $1.96$ test second-order spatial accuracy independently of the minimizer.}
\label{fig:conv}
\end{figure}

The cell-averaged free-space kernels have a second-order spatial approximation, despite the spectral treatment of derivatives. The kernel-order gate isolates this approximation from the minimizer: fitting $|\Phi(0;\Delta x)-\Phi(0)_{\rm exact}|\propto\Delta x^p$ for the analytic Gaussians gives $p=1.93$ for $1/r$ in 2D, $p=1.98$ for $-\ln r$ in 2D and $p=1.96$ for $1/r$ in 3D (Fig.~\ref{fig:conv}). The untrapped Schr\"odinger--Newton benchmark of Sec.~\ref{ssec:refs} separately tests the energy against its reference limit. Neither calculation alone establishes the error of the trapped 3D showcase, which is tested here using release \becver.

The release-specific study fixes $d=3$, $s=2$, $c=1/2$, $\Omega=0$, $\beta_2=100$, $\beta_3=0$ and $\GC=20$, with the Newton kernel. A source-pinned one-cell protocol on one Tesla T4 combines four grids at $L=8$, padding two, with separate fixed-spacing box, padding, initial-state and tighter-residual controls: eleven physical solves in total. All use float64/complex128, disable energy-plateau stopping and attain their requested relative residual. The grid series starts from the normalized, noise-free Gaussian; the independent TF start uses the recorded noise and seed. Checkpoints are written after chunks of at most 256 iterations, restarting the unchanged solver's CG/BB history between chunks. Thus the recorded times are execution diagnostics, not comparisons with uninterrupted solver timings.

\begin{figure}[t]
\centering
\includegraphics[width=\linewidth]{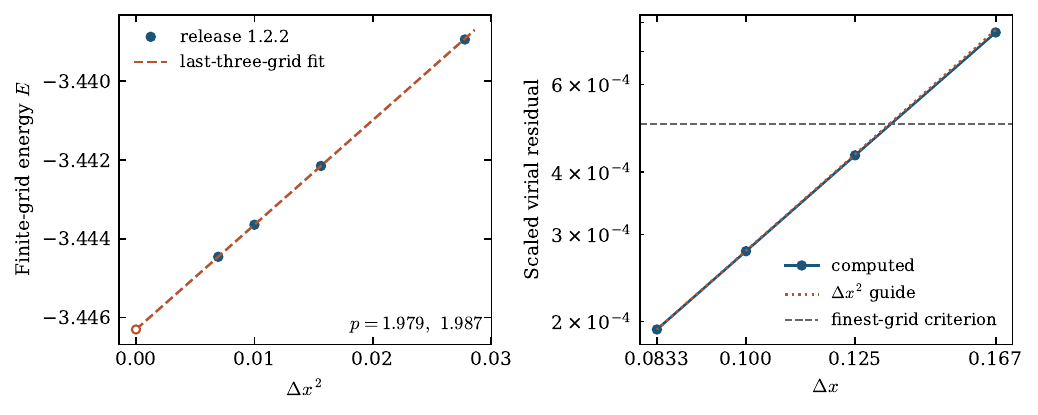}
\caption{Release-\becver\ trapped-3D study. Left: finite-grid energy versus $\Delta x^2$ and the fit to the last three grids. Right: scaled virial residual versus $\Delta x$; the dashed horizontal line is the predeclared finest-grid criterion $5\times10^{-4}$, not a required threshold for every coarse grid. The reported energy orders use unequal spacings.}
\label{fig:trapped-refinement}
\end{figure}

Table~\ref{tab:conv} gives the four-grid series. Using the actual unequal spacings, the observed energy orders are $1.979$ for $N=96,128,160$ and $1.987$ for $N=128,160,192$. Between the last two grids the scaled energy change is $2.36\times10^{-4}$ and the scaled chemical-potential change $1.90\times10^{-4}$; the relative changes of RMS radius and peak density are $1.10\times10^{-4}$ and $3.72\times10^{-4}$. A least-squares fit $E(\Delta x)=E_0+a\Delta x^2$ to the last three grids gives $E_0\simeq-3.44630075$ (Fig.~\ref{fig:trapped-refinement}). Its correction to the finest energy is $5.35\times10^{-4}$ after division by $\max(1,|E_0|)$. This is a finite-resolution extrapolation, not a certified continuum error bound or an assertion of $10^{-8}$ continuum accuracy.

\begin{table}[t]
\centering
\caption{Source-pinned release-\becver\ refinement of the trapped 3D Newton case, $L=8$, padding two. $r_{\rm res}$ is the relative stationary residual, $r_{\rm vir}$ the scaled virial residual of Eq.~\eqref{eq:virial}, and $n_{90}=R_{90}/\Delta x$. Here $R_{90}$ is a trap-centred shell-histogram estimate with bin width $\Delta x/8$; it is not mixed with the older sorted-radius estimates. Energies and chemical potentials are finite-grid outputs in code units.}
\label{tab:conv}
\small
\setlength{\tabcolsep}{4pt}
\begin{tabular}{@{}rrrrrrr@{}}
\toprule
$N$ & $\Delta x$ & $E$ & $\mu$ & $r_{\rm res}$ & $r_{\rm vir}$ & $n_{90}$ \\
\midrule
96  & 0.166667 & $-3.43893992$ & $-8.42126971$ & $6.48\times10^{-7}$ & $7.63\times10^{-4}$ & 10.69 \\
128 & 0.125000 & $-3.44214910$ & $-8.42758376$ & $6.46\times10^{-7}$ & $4.32\times10^{-4}$ & 14.19 \\
160 & 0.100000 & $-3.44364259$ & $-8.43052242$ & $9.67\times10^{-7}$ & $2.77\times10^{-4}$ & 17.69 \\
192 & 0.083333 & $-3.44445602$ & $-8.43212289$ & $8.06\times10^{-7}$ & $1.93\times10^{-4}$ & 21.19 \\
\bottomrule
\end{tabular}
\end{table}

The remaining controls separate spatial effects from incomplete minimization (Table~\ref{tab:refine-controls}). Changing padding two to three at $N=96$ and 128 changes the scaled energy by at most $1.04\times10^{-15}$ and the relative density $L^2$ norm by at most $2.56\times10^{-15}$; each pair uses the identical initial array. The box study uses $L=6,8,10,12$ with $N=96,128,160,192$, respectively, keeping $\Delta x=0.125$. The maximum adjacent-box energy change is $3.84\times10^{-13}$, and the relative density difference on their common, exactly aligned grid region is $3.60\times10^{-7}$. This box comparison is at the stated spacing, not at the finest spacing of the grid series. Boundary mass is checked on every grid. A separately written NumPy/SciPy evaluation of the saved $N=96$ and 128 states, without importing \becgpp, agrees with the recorded energies to scaled differences below $1.30\times10^{-15}$ and with the relative stationary residuals to absolute differences below $1.55\times10^{-17}$. This tests the same discrete functional independently, rather than performing another minimization.

\begin{table}[t]
\centering
\caption{Controls for Table~\ref{tab:conv}. Energy differences use $|E_a-E_b|/\max(1,|E_b|)$; density differences use the relative $L^2$ norm. Padding and box entries are maxima over the listed pairs. A dash denotes a metric not used for that control. The original configurations, fields, traces and acceptance criteria accompany the results.}
\label{tab:refine-controls}
\small
\begin{tabular}{@{}lrr@{}}
\toprule
Control & Scaled energy change & Relative density $L^2$ \\
\midrule
Padding 2/3 ($N=96,128$) & $1.03\times10^{-15}$ & $2.56\times10^{-15}$ \\
Box ($L=6,8,10,12$; fixed $\Delta x$) & $3.84\times10^{-13}$ & $3.60\times10^{-7}$ \\
TF/Gaussian start ($N=128$) & $6.45\times10^{-15}$ & $2.57\times10^{-7}$ \\
Residual target $10^{-6}/10^{-7}$ ($N=192$) & $4.40\times10^{-13}$ & --- \\
\bottomrule
\end{tabular}
\end{table}

The TF and Gaussian starts at $N=128$ reach the same energy within $6.46\times10^{-15}$ scaled difference. Tightening the $N=192$ residual target from $10^{-6}$ to $10^{-7}$ attains $8.16\times10^{-8}$ and changes its energy by only $4.40\times10^{-13}$, over eight orders below the last grid increment. These finite-start checks support the sampled branch without certifying global minimality. All eleven physical jobs and all predeclared comparisons pass; this conclusion applies to this non-rotating trapped case. In particular, it does not establish convergence of the rotating 3D example or of every parameter sweep.

\subsection{Comparison with independent references}
\label{ssec:refs}
The gate tests the ingredients; this subsection tests complete ground states against results obtained independently of this code.

\begin{figure}[t]
\centering
\includegraphics[width=0.6\linewidth]{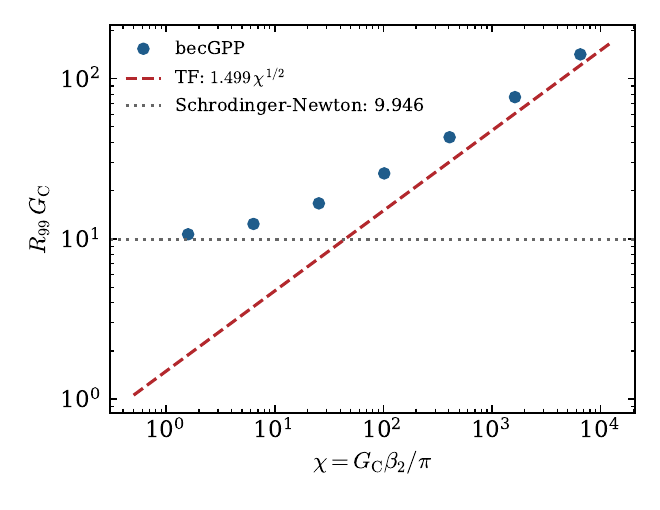}
\caption{Radius $R_{99}\GC$ of the untrapped self-gravitating condensate versus $\chi=\GC\beta_2/\pi$ (symbols; $\GC=10$, $N=160$--$192$, box half-width $L\ge1.4\,R_{99}$), with the non-interacting Schr\"odinger--Newton value $9.946$ (dotted) and the Thomas--Fermi $n=1$ polytrope $R_{99}\GC=1.499\,\chi^{1/2}$ (dashed).}
\label{fig:mr}
\end{figure}

\paragraph{Self-gravitating condensate without a trap.}
For $s=0$, $\Omega=0$ and the Newton kernel in 3D the functional~\eqref{eq:E} is that of a Newtonian boson star with contact interactions, and two limits are known. Without contact interaction ($\beta_2=0$) it is the Schr\"odinger--Newton ground state, for which Membrado \emph{et al.}~\cite{Membrado1989}, with the present-unit values quoted through Refs.~\cite{Chavanis2011,ChavanisDelfini2011}, give in the present units $E/\GC^2=-0.05426$, $\mu/\GC^2=-0.16278$ and $R_{99}\GC=9.946$. In the Thomas--Fermi limit of strong repulsion the density is the $n=1$ polytrope $\rho\propto\sin(kr)/kr$ with $k^2=4\pi\GC/\beta_2$, radius $R=\pi/k$, $R_{99}=0.954242\,R$, $\mu_{\rm TF}=-\GC k/\pi$ and $E_{\rm TF}=-\beta_2k^3/8\pi^2$~\cite{Chavanis2011}. Table~\ref{tab:sn} lists the non-interacting case on four grids, with $\GC=10$ on $[-3,3]^3$, and its Richardson extrapolation in $\Delta x^2$. The finest grid is already within $7\times10^{-4}$ of the literature energy; the extrapolated energy and chemical potential agree with it to $7\times10^{-5}$ and $8\times10^{-5}$, and $R_{99}$ to $5\times10^{-4}$, the precision to which $R_{99}$ is quoted. Figure~\ref{fig:mr} shows $R_{99}\GC$ against the interaction parameter $\chi=\GC\beta_2/\pi$ (the variable $\chi=4GM^2ma/\hbar^2$ of Ref.~\cite{ChavanisDelfini2011}), which interpolates between the two limits; every run converged to a residual below $10^{-7}$ with a virial residual between $4\times10^{-5}$ and $4\times10^{-4}$. Over the four largest couplings, $\chi=10^{2}$ to $6.5\times10^{3}$, the relative deviations from the Thomas--Fermi values decrease as power laws, with fitted exponents $\chi^{-0.44}$ for $\mu$, $\chi^{-0.41}$ for $E$ and $\chi^{-0.34}$ for $R_{99}$. At $\chi=6.5\times10^{3}$ the chemical potential and energy are $3.0\%$ and $5.3\%$ smaller in magnitude than their Thomas--Fermi values and $R_{99}$ is $17\%$ larger. The radius converges most slowly because $R_{99}$ is set by the quantum-pressure tail beyond the sharp polytropic edge. This benchmark uses the untrapped problem ($s=0$), which the showcase runs of Sec.~\ref{sec:results} do not.

\begin{table}[t]
\centering
\caption{Non-interacting self-gravitating ground state ($s=0$, $\beta_2=0$, $\GC=10$, $L=3$) against the Schr\"odinger--Newton values. Every grid converged to a relative residual below $10^{-7}$ in $331$--$337$ iterations; the virial residual falls from $1.0\times10^{-3}$ to $2.5\times10^{-4}$. ``Extrap.'' is a least-squares fit $a+b\,\Delta x^2$ to the three finest grids.}
\label{tab:sn}
\begin{tabular}{@{}rcccc@{}}
\toprule
$N$ & $\Delta x$ & $E/\GC^2$ & $\mu/\GC^2$ & $R_{99}\GC$ \\
\midrule
96  & 0.0625 & $-0.054120$ & $-0.162091$ & $9.961$ \\
128 & 0.0469 & $-0.054179$ & $-0.162384$ & $9.955$ \\
160 & 0.0375 & $-0.054207$ & $-0.162522$ & $9.957$ \\
192 & 0.0313 & $-0.054222$ & $-0.162597$ & $9.952$ \\
extrap. & 0 & $-0.054256$ & $-0.162767$ & $9.951$ \\
\midrule
literature & & $-0.05426$ & $-0.16278$ & $9.946$ \\
\bottomrule
\end{tabular}
\end{table}

\paragraph{Independent imaginary-time solver.}
As a check on the minimizer itself we solve four cases (2D harmonic, 2D vortex lattice at $\Omega=0.9$, 3D harmonic, 3D trapped self-gravitating) with a separately written imaginary-time split-step Fourier solver, the normalized gradient flow with Strang splitting~\cite{BaoDu2004} and, for rotation, alternating-direction splitting of $\Lz$~\cite{Bao2006}, started from the same seed. For the two harmonic cases and the trapped self-gravitating one, the imaginary-time energies, Richardson-extrapolated in the time step, agree with those of \becgpp\ to $2.3\times10^{-10}$, $3.5\times10^{-10}$ and $1.3\times10^{-10}$ (relative). The two methods share the discretization, so this agreement tests the minimizer: the attained non-rotating energies agree for the tested discrete problems. This does not certify a global minimum. For the vortex lattice the imaginary-time flow had not converged after $1.6\times10^{5}$ steps, and its energy was still $4.2\times10^{-4}$ above that of \becgpp. A same-seed time-to-accuracy comparison with version \becrc\ is given in Sec.~\ref{sec:perf}. The scripts that produce the table are shipped in \texttt{benchmarks/}.

\subsection{Independent verification}
\label{ssec:candidate}
The numerical comparisons of this subsection were made with the release candidate \becrc\ (Sec.~\ref{ssec:prov}) on a Windows CPU (Python 3.12, PyTorch 2.14) and on one Tesla T4 (Python 3.13, PyTorch 2.11.0+cu128, CUDA 12.8). Configurations, source hashes, initial and returned states, stopping statuses and per-run outputs are included in the reproducibility data. These records distinguish verification of the discrete functional from convergence of a minimization and from spatial convergence.

A separately written NumPy/SciPy implementation constructs its own spectral operators, quadrature cell averages and linear convolution for the same discrete functional. Evaluated on the returned PCG states, its energies agree with those of \becgpp\ to a scaled difference of at most $3.52\times10^{-15}$, using the energy normalization of Table~\ref{tab:candidate}. At each initial state, a directional central-difference check of its gradient, with perturbation $10^{-5}$ along one normalized random direction, has error at most $5.48\times10^{-10}$ after division by the larger of one and the absolute finite-difference derivative. These checks exercise the functional and a directional derivative separately from the optimizer.

L-BFGS minimization of that functional from the same initial states gives the ten energy comparisons of Table~\ref{tab:candidate}. All meet the predeclared scaled-energy tolerance $2\times10^{-7}$: the largest non-rotating difference is $3.31\times10^{-11}$ and the rotating difference $9.49\times10^{-9}$. L-BFGS terminated by its relative-energy-reduction criterion in each case. All ten PCG runs stopped after repeated line-search failure above their requested residual $10^{-8}$; the attained values, $1.6\times10^{-8}$ to $1.4\times10^{-7}$, are listed. Thus the energy agreement does not certify that this stricter stationarity target was met, nor does agreement on one discretization establish continuum accuracy or global minimality. The coarse Schr\"odinger--Newton case has virial residual $7.26\times10^{-3}$, which refining to $N=64$ lowers to $2.17\times10^{-3}$; these coarse cases do not replace the high-resolution extrapolation of Table~\ref{tab:sn}.

Four direct-sum checks of the long-range field on CUDA (Newton in 2D and 3D, logarithmic, and finite-width quasi-2D) agree with the FFT convolution to a scaled maximum-norm discrepancy of at most $6.12\times10^{-14}$. Here the normalization is $\max(1,\|\Phi_{\rm direct}\|_\infty)$; this is not a pointwise relative error near zeros of the field. Starting from identical saved initial states, CPU and GPU solves give scaled energy differences below $1.84\times10^{-15}$ in three non-rotating cases and $2.53\times10^{-10}$ in a rotating case, all four reaching the residual target $10^{-6}$. For this comparison the denominator is $\max(1,|E_{\rm CPU}|)$.

Four grid, box and padding studies met their predeclared finite-grid criteria: the largest energy change between the last two grids is $4.07\times10^{-3}$ (the 3D Schr\"odinger--Newton case), whereas changes of padding and box size are at most $1.16\times10^{-15}$ and $5.80\times10^{-11}$. These changes are divided by $\max(1,|E_{\rm finest}|)$. They test sensitivity at the sampled resolutions, not continuum accuracy at $10^{-8}$. The test suite of version \becver\ (109 tests, Sec.~\ref{ssec:install}) passes on the CPU with Python 3.9, 3.11 and 3.12; the suite of \becrc\ (97 tests) also passed on the Tesla T4. A separate source-pinned run of release \becver\ on 31 October 2026 passed all 109 tests on one Tesla T4 in 28.991\,s (JUnit time), with zero failures, errors or skipped cases. All 109 unique test identifiers match the release CPU CI suite. The recorded Python 3.13.15, PyTorch 2.11.0+cu128 and CUDA 12.8 environment, 27 normalized source/test hashes, worker code and full logs are retained. This is release-specific CUDA evidence, separately from the earlier rc1 comparisons; its accompanying trapped-3D refinement is reported in Sec.~\ref{ssec:refinement}.

\begin{table}[t]
\centering
\caption{Independent same-grid energy check of version \becrc\ on CUDA. $\delta E=|E_{\rm PCG}-E_{\rm L-BFGS}|/\max(1,|E_{\rm L-BFGS}|)$. Residuals are those of PCG; none reached the requested $10^{-8}$. Full configurations and stop statuses are retained.}
\label{tab:candidate}
\small
\begin{tabular}{@{}lrrrr@{}}
\toprule
Case & $N$ & $E_{\rm PCG}$ & $\delta E$ & $r_{\rm res}$ \\
\midrule
2D harmonic & 48 & 3.94594419 & $2.3\times10^{-16}$ & $2.7\times10^{-8}$ \\
2D quartic & 48 & 2.73965460 & $1.6\times10^{-14}$ & $8.1\times10^{-8}$ \\
2D quintic & 48 & 1.30315915 & $5.1\times10^{-16}$ & $4.0\times10^{-8}$ \\
2D Newton & 48 & 1.06546647 & $1.7\times10^{-15}$ & $7.0\times10^{-8}$ \\
2D logarithmic & 48 & 2.98142081 & $8.9\times10^{-16}$ & $1.6\times10^{-8}$ \\
Quasi-2D & 48 & 1.26451231 & $8.1\times10^{-15}$ & $5.6\times10^{-8}$ \\
Free cubic--quintic & 48 & -5.66189683 & $5.6\times10^{-15}$ & $1.4\times10^{-7}$ \\
3D harmonic & 24 & 2.37342933 & $7.5\times10^{-16}$ & $2.3\times10^{-8}$ \\
3D Schr\"odinger--Newton & 32 & -5.31688553 & $3.3\times10^{-11}$ & $3.2\times10^{-8}$ \\
2D rotating lattice & 64 & 3.19037126 & $9.5\times10^{-9}$ & $7.2\times10^{-8}$ \\
\bottomrule
\end{tabular}
\end{table}

\subsection{Controlled sensitivity to the shift and trial step}
\label{ssec:ablation}
To assess two implementation choices without changing the discrete physics, we ran a $2\times2$ CPU study of version \becver. The controls replace the bulk-median shift of Eq.~\eqref{eq:precond} by the positive constant $\sigma=1$, or disable the BB blend while retaining accepted-step growth, step bounds, preconditioned CG, restarts and Armijo backtracking. They do not reproduce the energy-based shift or second-variation step of another published solver, and cannot establish superiority over such a solver. The production modules are unchanged; the supplied \texttt{cpc\_ablation.py} records the derived function and source hashes.

Four cases use a harmonic trap $c=1/2$, $s=2$: a 2D gas ($\beta_2=200$, $N=64$, $L=8$), a rotating 2D gas ($\beta_2=100$, $\Omega=0.8$, $N=64$, $L=9$), a 3D gas ($\beta_2=100$, $N=32$, $L=6$), and the same 3D gas with Newton attraction $\GC=20$ and padding two. Other couplings and rotation are zero. Within each case every variant starts from the identical stored normalized array, with random seed zero; the rotating case uses the triangular seed and the others the TF seed. We request residual $10^{-6}$, disable energy-based stopping and allow 3000 iterations (6000 for rotation). Computation uses float64/complex128, two CPU threads, Python 3.12 and PyTorch 2.14 on Windows. Each solve follows a three-iteration warm-up; the order of variants rotates between three timing repeats. These repeats assess run-time variability for one initial state, not robustness over random seeds.

\begin{table}[t]
\centering
\caption{Controlled CPU study. M/F: median/fixed-$1$ shift; BB/off: BB blend enabled/disabled. Iterations, trial-energy calls and residuals are identical across the three repeats; time is the median solve time, including final diagnostics but excluding grid and seed construction. Energy calls include the initial energy and all line-search trials, excluding final diagnostic-only evaluations. A dagger marks failure to attain the residual target. The coarse 3D grids test optimizer sensitivity, not continuum convergence.}
\label{tab:ablation}
\small
\begin{tabular}{@{}llrrrr@{}}
\toprule
Case & Shift/step & Iterations & Energy calls & Time (s) & Residual \\
\midrule
2D gas & M/BB & 159 & 180 & 1.07 & $6.50\times10^{-7}$ \\
 & M/off & 148 & 172 & 1.48 & $7.09\times10^{-7}$ \\
 & F/BB & 359 & 396 & 2.40 & $5.70\times10^{-7}$ \\
 & F/off & 168 & 197 & 0.95 & $6.85\times10^{-7}$ \\
\addlinespace
2D rotating & M/BB & 2857 & 3913 & 21.60 & $9.16\times10^{-7}$ \\
 & M/off & 2879 & 3285 & 20.35 & $9.98\times10^{-7}$ \\
 & F/BB & 3450 & 7335 & 33.71 & $9.97\times10^{-7}$ \\
 & F/off & $6000^\dagger$ & 6878 & 40.18 & $5.26\times10^{-6}$ \\
\addlinespace
3D gas & M/BB & 92 & 106 & 2.46 & $7.41\times10^{-7}$ \\
 & M/off & 127 & 146 & 3.52 & $9.76\times10^{-7}$ \\
 & F/BB & 155 & 213 & 4.25 & $9.84\times10^{-7}$ \\
 & F/off & 121 & 143 & 2.81 & $8.45\times10^{-7}$ \\
\addlinespace
3D Newton & M/BB & 135 & 251 & 9.77 & $9.99\times10^{-7}$ \\
 & M/off & 132 & 154 & 6.31 & $9.89\times10^{-7}$ \\
 & F/BB & 125 & 142 & 5.59 & $9.88\times10^{-7}$ \\
 & F/off & 144 & 168 & 6.75 & $8.80\times10^{-7}$ \\
\bottomrule
\end{tabular}
\end{table}

Of 48 solves, 45 attain the requested residual. The fixed-shift/no-BB rotating variant reaches the iteration cap in all repeats; its scaled energy difference from M/BB is $3.43\times10^{-8}$ despite residual $5.26\times10^{-6}$. Among successful variants in each case the largest scaled energy spread is $1.47\times10^{-9}$, using division by $\max(1,|E_{\rm M/BB}|)$. Table~\ref{tab:ablation} shows no universally fastest choice. The median shift reduces iterations compared with fixed-$1$ when BB is enabled in the local cases, but fixed-$1$/BB is faster for the coarse Newton case, where the median shift reaches its lower bound $0.5$. Disabling BB reduces trial-energy calls for the rotating median-shift case and for this Newton case; it increases them for the 3D local gas. Operation counts provide a timing-independent comparison on this protocol. CPU timing medians, measured on a shared workstation, are not GPU speedups or a parameter-wide performance guarantee, and these tests do not close the trapped-3D spatial-refinement limitation.

\section{Illustrative results}
\label{sec:results}

The eight configurations of Table~\ref{tab:singles} were computed with version \becrc. Every selected state attained relative residual $10^{-4}$, with virial residual between $8.6\times10^{-8}$ and $4.3\times10^{-4}$. The two rotating cases with three configured seeds retain the lowest-energy candidate among those actually tried; this is not a certificate of a global minimum. The images and TF profiles below are plotted from those saved states and stored TF fields. The parameter sweeps were run with earlier versions (Table~\ref{tab:prov}); the two rotating sweeps used continuation and three fresh seeds per point (Sec.~\ref{ssec:stop}).

\begin{table}[t]
\centering
\caption{Showcase stationary states computed with version \becrc\ on a Tesla T4. All selected cases attained residual $10^{-4}$. Lowest energy means lowest among tested seeds; the rotating 3D state is illustrative. $\wLLL$ is reported for rotating 2D runs only; $R_{90}^{\rm TF}$ is computed from the stored TF field. The self-gravitating rows are trapped ($s=2$); the untrapped reference is treated in Sec.~\ref{ssec:refs}.}
\label{tab:singles}
\resizebox{\linewidth}{!}{%
\begin{tabular}{@{}lcccrrrrrrr@{}}
\toprule
Configuration & $d$ & $s$ & $\Omega$ & {$E$} & {$\mu$} & {$\langle\Lz\rangle$} & {$N_v$} & {$\wLLL$} & {$R_{90}$} & {$R_{90}^{\rm TF}$} \\
\midrule
Harmonic repulsive & 2 & 2 & 0.0 & 5.4625 & 8.0693 & 0.00 & 0 & {--} & 3.36 & 3.30 \\
Rotating lattice & 2 & 2 & 0.9 & 3.3644 & 4.5986 & 10.33 & 19 & {0.96} & 5.04 & 5.00 \\
Self-grav., $\Omega=1$ & 2 & 2 & 1.0 & -0.1376 & -1.2925 & 6.88 & 12 & {1.00} & 3.84 & 3.46 \\
Cubic--quintic droplet & 2 & 2 & 1.0 & -38.8756 & -42.9173 & 0.00 & 0 & {0.48} & 0.64 & 0.62 \\
Quartic trap & 2 & 4 & 0.0 & 8.2682 & 13.4654 & -0.00 & 0 & {--} & 2.32 & 2.30 \\
Self-grav., trapped & 3 & 2 & 0.0 & -3.4421 & -8.4276 & 0.00 & 0 & {--} & 1.77 & 1.55 \\
Rotating oblate & 3 & 2 & 0.9 & 1.3278 & 0.8663 & 2.07 & 3 & {--} & 2.79 & 2.72 \\
Planar $1/r$ ($l_z\to0$) & q2D & 2 & 0.0 & 2.3503 & 2.9159 & -0.00 & 0 & {--} & 2.60 & 2.49 \\
\bottomrule
\end{tabular}}
\end{table}

\subsection{Thomas--Fermi across interaction families}
\begin{figure}[t]
\centering
\begin{minipage}{0.48\linewidth}\centering
\includegraphics[width=\linewidth]{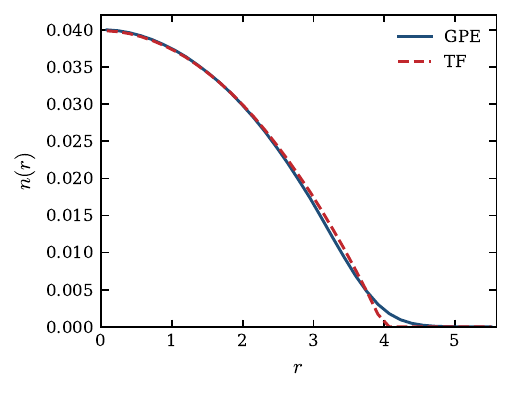}\\[-1pt]{\footnotesize (a) harmonic repulsive}
\end{minipage}\hfill
\begin{minipage}{0.48\linewidth}\centering
\includegraphics[width=\linewidth]{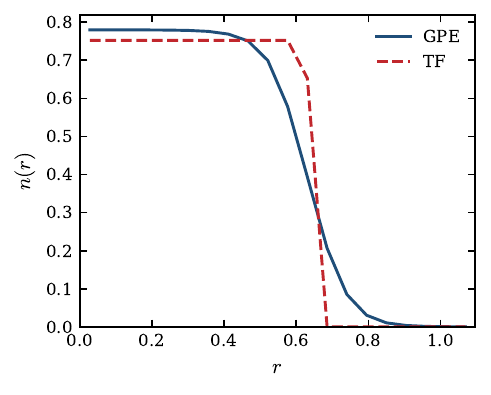}\\[-1pt]{\footnotesize (b) cubic--quintic flat-top}
\end{minipage}

\vspace{4pt}
\begin{minipage}{0.48\linewidth}\centering
\includegraphics[width=\linewidth]{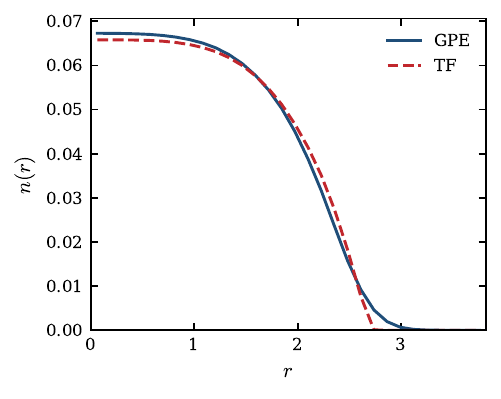}\\[-1pt]{\footnotesize (c) quartic trap}
\end{minipage}\hfill
\begin{minipage}{0.48\linewidth}\centering
\includegraphics[width=\linewidth]{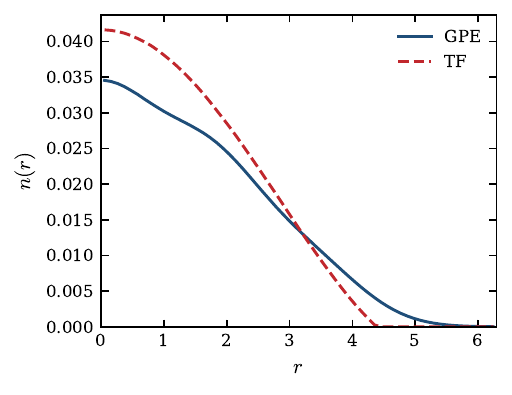}\\[-1pt]{\footnotesize (d) self-gravitating}
\end{minipage}
\caption{Radial density (solid) and stored Thomas--Fermi envelope (dashed) for four interaction families (version \becrc). The self-gravitating panel (d) is azimuthally averaged over its vortex lattice.}
\label{fig:tf}
\end{figure}

The dispatcher of Sec.~\ref{sec:diag} is exercised by four of the showcase runs, one per family (Fig.~\ref{fig:tf}). For the repulsive harmonic gas the numerical density and the inverted parabola coincide except in the thin kinetic boundary layer at the edge. For the cubic--quintic droplet the density develops a plateau near the predicted flat-top value $\rho_0=0.75$: the numerical peak is $0.780$ and $\mu=-42.92$ against $\mu_{\rm TF}=-46.875$. The residual differences of $4\%$ and $8\%$ are the finite-size (surface) correction of a droplet only a few healing lengths across, and they vanish as the droplet grows relative to the healing length (Sec.~\ref{ssec:cq}). The compressed nonlocal envelope follows the self-gravitating droplet away from its vortex-depleted core, with $R_{90}$ within $10\%$, and the quartic-trap density follows the corresponding $r^4$ TF profile. That a single extractor supplies a meaningful reference in all four cases, exact where the TF approximation holds and approximate elsewhere, is the practical statement of the code's generality.

\subsection{Rotation: vortex lattices and the LLL}
\begin{figure}[t]
\centering
\begin{minipage}{0.47\linewidth}\centering
\includegraphics[width=\linewidth]{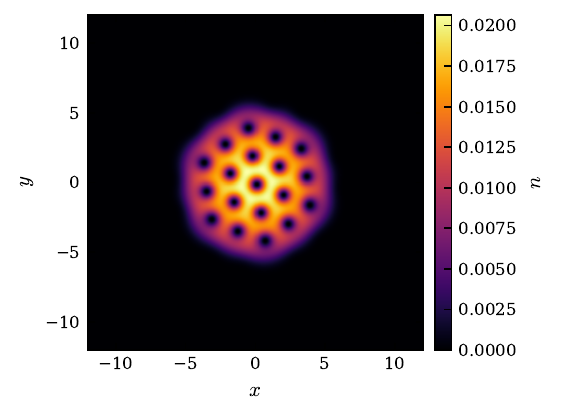}\\[-1pt]{\footnotesize (a) density, $\Omega=0.9$}
\end{minipage}\hfill
\begin{minipage}{0.47\linewidth}\centering
\includegraphics[width=\linewidth]{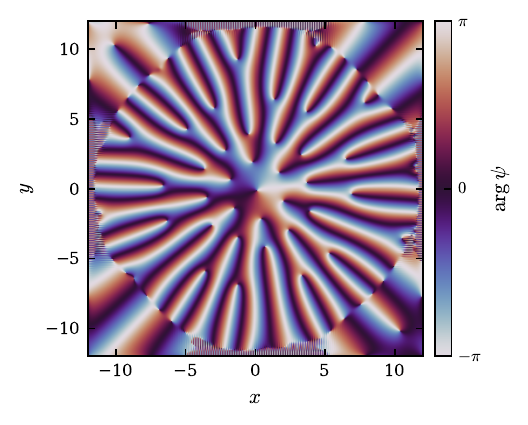}\\[-1pt]{\footnotesize (b) phase, $\Omega=0.9$}
\end{minipage}

\vspace{4pt}
\begin{minipage}{0.47\linewidth}\centering
\includegraphics[width=\linewidth]{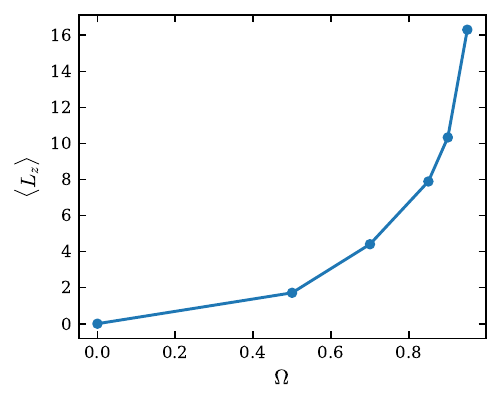}\\[-1pt]{\footnotesize (c) $\langle\Lz\rangle$ vs $\Omega$}
\end{minipage}\hfill
\begin{minipage}{0.47\linewidth}\centering
\includegraphics[width=\linewidth]{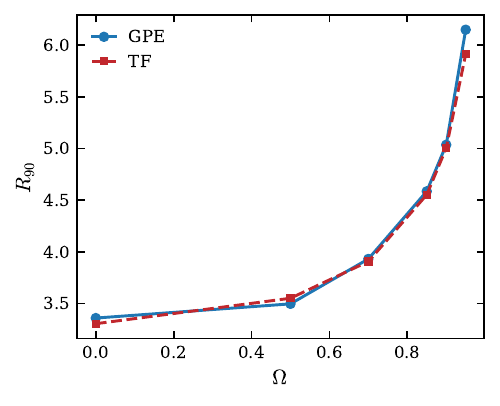}\\[-1pt]{\footnotesize (d) $R_{90}$ vs $\Omega$}
\end{minipage}
\caption{Rotating harmonic BEC. (a,b) Density and phase of the 19-vortex triangular lattice at $\Omega=0.9$. (c,d) Rotation sweep (version 1.1): angular momentum $\langle\Lz\rangle$ and radius $R_{90}$ with its TF comparison versus $\Omega$. The vortex number over the same sweep is $0,2,7,14,19,37$ ($\beta_2=200$, $N=384$, $L=12$).}
\label{fig:lattice}
\end{figure}

At $\Omega=0.9$ in a harmonic trap the ground state is a 19-vortex Abrikosov lattice (Fig.~\ref{fig:lattice}(a,b)); the density carries the triangular array and the phase winds by $2\pi$ around each core. Sweeping $\Omega$ from $0$ to $0.95$ (Fig.~\ref{fig:lattice}(c,d)) the angular momentum rises from $0$ to $16.3$ and the vortex count from $0$ through $2,7,14,19$ to $37$, and the TF radius (in-plane centrifugal profile) tracks $R_{90}$ to within $4\%$ throughout. The LLL weight grows to $0.99$ and the mean-field LLL parameter $\lambda_{\rm LLL}=\beta_2\rho_{\max}/(1+\Omega)$ falls from $5.0$ at $\Omega=0.5$ to $2.2$ at $\Omega=0.9$ and $1.6$ at $\Omega=0.95$, as the expanding cloud dilutes: the condensate approaches the LLL but, at $\beta_2=200$, is still a Thomas--Fermi vortex lattice whose smooth envelope happens to overlap strongly with the LLL. The critically rotating self-gravitating droplet below crosses into the LLL.

\subsection{Self-gravity: profiles, scaling and flattening}
\begin{figure}[t]
\centering
\begin{minipage}{0.48\linewidth}\centering
\includegraphics[width=\linewidth]{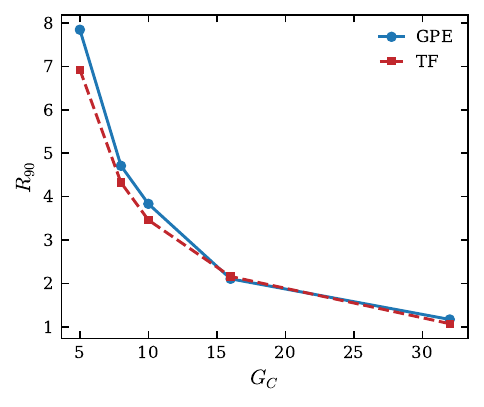}\\[-1pt]{\footnotesize (a) $R_{90}$ vs $\GC$}
\end{minipage}\hfill
\begin{minipage}{0.48\linewidth}\centering
\includegraphics[width=\linewidth]{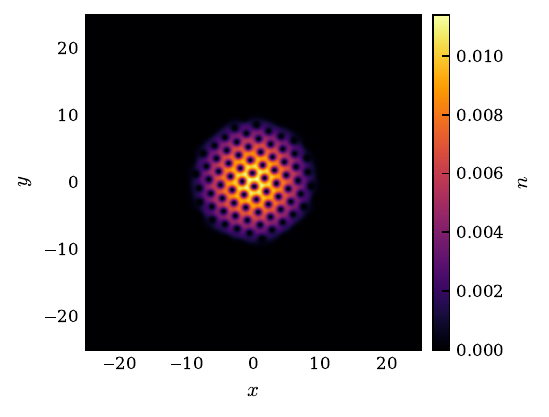}\\[-1pt]{\footnotesize (b) density at $\GC=5$}
\end{minipage}
\caption{Self-gravitating 2D condensate at critical rotation: (a) $R_{90}$ and its compressed-TF value versus $\GC$; (b) the 75-vortex state at $\GC=5$.}
\label{fig:gcsweep}
\end{figure}

\begin{figure}[t]
\centering
\begin{minipage}{0.48\linewidth}\centering
\includegraphics[width=\linewidth]{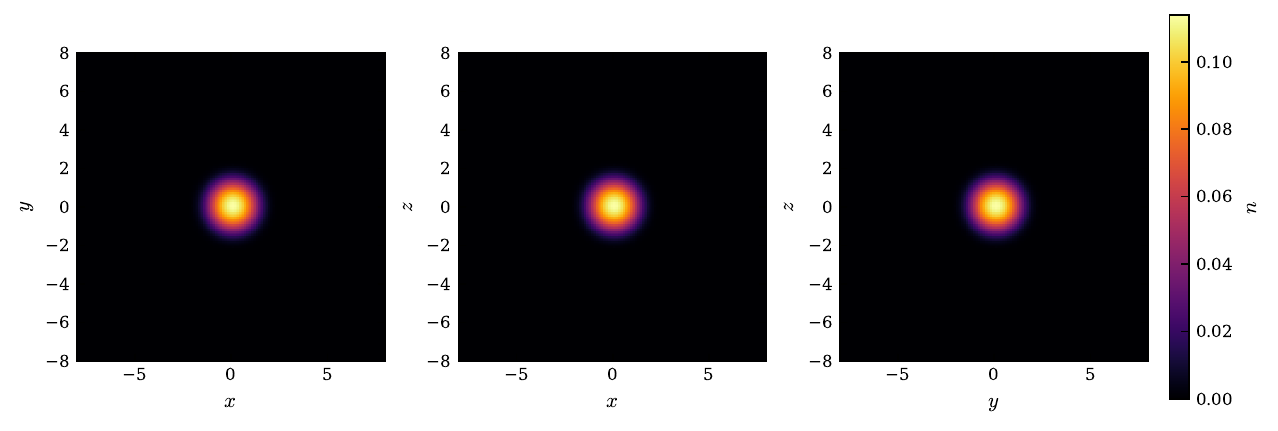}\\[-1pt]{\footnotesize (a) density slices}
\end{minipage}\hfill
\begin{minipage}{0.48\linewidth}\centering
\includegraphics[width=\linewidth]{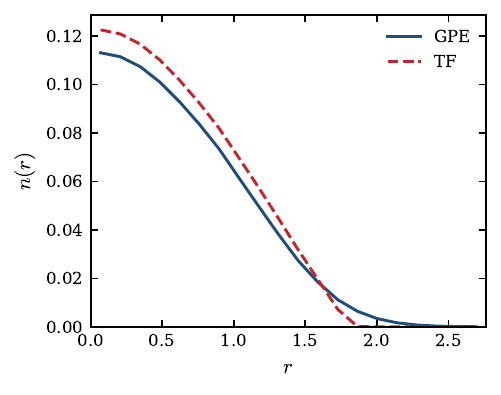}\\[-1pt]{\footnotesize (b) radial density vs TF}
\end{minipage}

\caption{Non-rotating, harmonically trapped 3D self-gravitating condensate computed with version \becrc: (a) orthogonal density slices (spherical), (b) radial density against the compressed TF envelope. Release-specific convergence evidence for the same physical parameters is given in Sec.~\ref{ssec:refinement}.}
\label{fig:boson}
\end{figure}

For a non-rotating, harmonically trapped 3D condensate with the Newton kernel the density is a smooth spherical profile (the oblateness differs from unity by less than $3\times10^{-8}$), which the compressed TF envelope follows with an $R_{90}$ smaller by $12\%$ at this moderate coupling (Fig.~\ref{fig:boson}a,b). The source-pinned study of Sec.~\ref{ssec:refinement} supplies quantitative grid, box, padding, seed and minimization checks for these non-rotating trapped parameters. In two dimensions at critical rotation ($\Omega=1$, $\beta_2=100$, Newton kernel) the sweep over $\GC=32,16,10,8,5$ follows the droplet from a compact vortex-free state to a large vortex lattice (Fig.~\ref{fig:gcsweep}). $R_{90}$ grows from $1.17$ to $7.85$, and the vortex number grows through $0,1,12,19$ to $75$. The product $R_{90}\GC$ stays between $34$ and $39$ over this factor of $6.4$ in $\GC$, the scaling $R\propto1/\gamma$ anticipated in Sec.~\ref{sec:model} for the planar $1/r$ interaction. The compressed TF radius tracks $R_{90}$ to within $12\%$, and $\wLLL$ rises from $0.93$ to $1.00$ while $\lambda_{\rm LLL}=\beta_2\rho_{\max}/2$ falls from $20.5$ to $0.57$: the weakly bound droplets at small $\GC$ are genuine LLL states, the compact ones at large $\GC$ are not. At $\GC=16$ the continuation candidate is the vortex-free state ($E=-1.9737$), while a triangular seed gives the one-vortex ground state ($E=-2.0538$); keeping both candidates is what places the sweep on the ground-state branch. All points converged to a residual of $10^{-4}$ except $\GC=5$, whose 75-vortex state stopped at the $8\times10^{4}$-iteration cap with residual $6.3\times10^{-4}$; its energy is $0.72263$. This endpoint remains illustrative and is not represented as a residual-converged ground state.

\begin{figure}[t]
\centering
\includegraphics[width=0.92\linewidth]{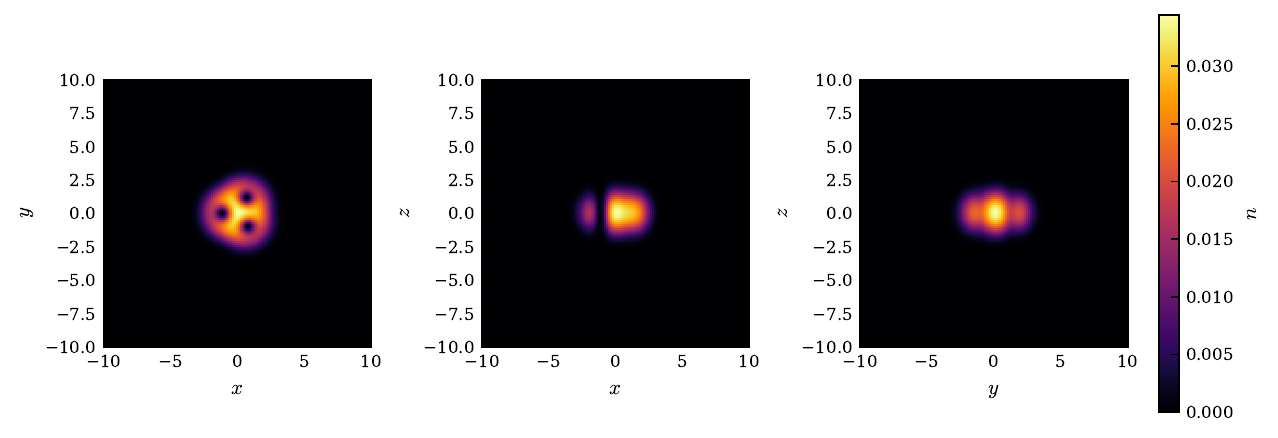}
\caption{Illustrative rotating 3D self-gravitating condensate at $\Omega=0.9$: density in the $z=0$ midplane (left, three vortices) and in the $x$--$z$ and $y$--$z$ planes (centre, right). The state is flattened along the rotation axis, with oblateness $1.49$. The state has not been independently certified as a global minimum.}
\label{fig:rotating3d}
\end{figure}

Rotating the 3D self-gravitating cloud flattens it. At $\Omega=0.9$ the illustrative stationary state is oblate with oblateness $1.49$ and carries three vortex lines threaded along $z$; the $x$--$z$ and $y$--$z$ slices (Fig.~\ref{fig:rotating3d}) are visibly compressed relative to the midplane. This three-dimensional rotating example has not been independently certified as a global minimum; the accompanying quantitative checks focus on the non-rotating reference states. The flattening is inseparable from the angular momentum: a vortex-free real ground state of the rotating problem is spherical because the rotation term cancels, and it is the vortex-carrying, angular-momentum-bearing state that is oblate.

\subsection{Cubic--quintic droplets}
\label{ssec:cq}
Holding $\beta_3=250$ fixed and making $\beta_2$ more negative deepens the self-bound droplet: the flat-top density $\rho_0=-3\beta_2/4\beta_3$ takes the values $0.075$, $0.15$, $0.375$, $0.75$ and $1.5$ across the sweep, while $R_{90}$ shrinks from $1.84$ to $0.44$ and the binding energy grows. The numerical peak densities, $0.135$, $0.188$, $0.400$, $0.780$ and $1.541$, approach $\rho_0$ from above: the ratio falls from $1.80$ to $1.03$ as the droplet becomes large compared with its healing length. The small droplets are dominated by their surface and have no flat top.

\begin{figure}[t]
\centering
\includegraphics[width=0.6\linewidth]{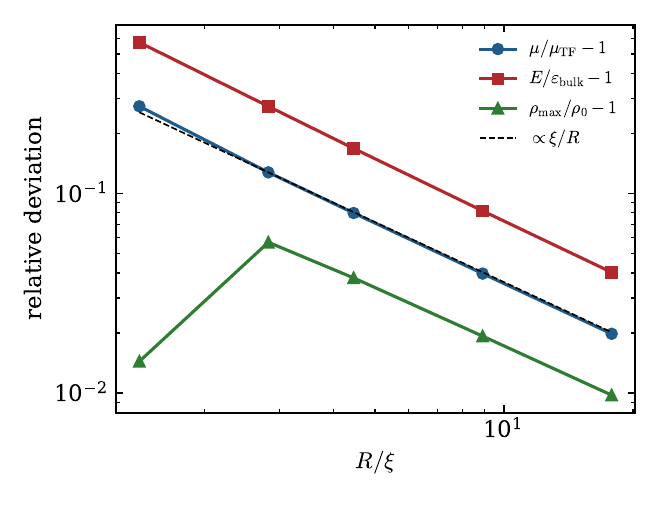}
\caption{Approach of free cubic--quintic droplets ($\rho_0=0.75$, $\beta_3=-\beta_2$) to the flat-top Thomas--Fermi limit: relative deviations of $\mu$, of the energy per particle and of the peak density versus $R/\xi$. The dashed line is $\propto\xi/R$.}
\label{fig:cq}
\end{figure}

To isolate this finite-size effect we fix $\rho_0=0.75$ and the TF radius $R=(\pi\rho_0)^{-1/2}$, set $\beta_3=-\beta_2$, and increase $|\beta_2|$ from $25$ to $4000$ for a droplet in free space ($s=0$, $\Omega=0$). The ratio of radius to healing length, $R/\xi$ with $\xi=|\mu_{\rm TF}|^{-1/2}$, then grows from $1.4$ to $17.8$ ($N=1024$ on $[-2.5,2.5]^2$), and the chemical potential and energy per particle converge to $\mu_{\rm TF}$ and the bulk value $\varepsilon(\rho_0)/\rho_0$ as a surface correction (Fig.~\ref{fig:cq}): for $R/\xi\ge4.5$ the deviations are $\mu/\mu_{\rm TF}-1=0.354\,\xi/R$ and $E/\varepsilon_{\rm bulk}-1=(0.72\text{--}0.75)\,\xi/R$, constant to $1\%$ and $4\%$ over a factor of four in $R/\xi$. The peak density exceeds $\rho_0$ by $1.0\%$ at the largest droplet, down from $5.7\%$. This is the flat-top limit of Eq.~\eqref{eq:flattop}, reached by the full solution rather than assumed, together with its leading finite-size law.

\section{Performance}
\label{sec:perf}
The measurements of this section, made with version \becrc, used one Tesla T4 (15\,360\,MiB reported by the driver), PyTorch 2.11.0+cu128, CUDA 12.8, Python 3.13.15 and driver 580.178.04. Two T4 devices were visible but each worker used only device 0; no multi-GPU speedup is claimed. CPU comparisons used the same instance's 2.0\,GHz Intel Xeon with exactly two PyTorch threads. All states and transforms used float64/complex128.

\subsection{Synchronized CPU--GPU measurements}
\begin{figure}[t]
\centering
\includegraphics[width=0.6\linewidth]{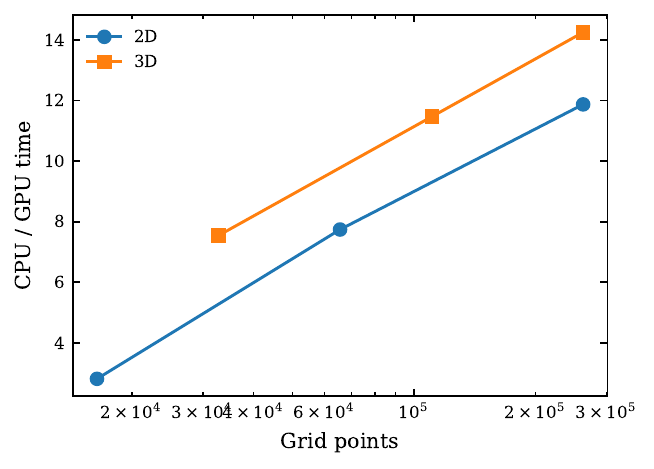}
\caption{CPU/GPU median solver-time ratio versus grid points. The workload and measurement scope are those of Table~\ref{tab:cpugpu}; each size uses one GPU.}
\label{fig:cpugpu}
\end{figure}

Table~\ref{tab:cpugpu} and Fig.~\ref{fig:cpugpu} report medians of three fresh-seed, fixed-80-iteration solves after warming FFT plans, kernels and the solver. CUDA was synchronized around each measured call. Grid construction was excluded; energy evaluation, line searches and residual work inside the solver were included. Every timed call completed all 80 iterations. The speedup ranges from $2.81$ to $11.88$ in 2D and from $7.54$ to $14.26$ in 3D. It describes this algorithm and workload on this instance, including host synchronization and memory transfers; it is not attributable to FFT throughput alone and is not a comparison with a many-core workstation. Full per-repeat records accompany the medians.

\begin{table}[t]
\centering
\caption{Synchronized fixed-iteration comparison (version \becrc). Median milliseconds per iteration over three runs of 80 iterations. Same physics, precision and seed on CPU and GPU; warm grid/kernel setup is excluded.}
\label{tab:cpugpu}
\begin{tabular}{@{}lrrrr@{}}
\toprule
Dimension & $N$ & CPU ms/iter & GPU ms/iter & CPU/GPU \\
\midrule
2D & 128 & 10.14 & 3.61 & 2.81 \\
2D & 256 & 32.90 & 4.25 & 7.74 \\
2D & 512 & 127.44 & 10.73 & 11.88 \\
3D & 32 & 32.11 & 4.26 & 7.54 \\
3D & 48 & 75.16 & 6.55 & 11.47 \\
3D & 64 & 193.23 & 13.55 & 14.26 \\
\bottomrule
\end{tabular}
\end{table}

\subsection{Time to an energy target}
\begin{figure}[t]
\centering
\includegraphics[width=0.92\linewidth]{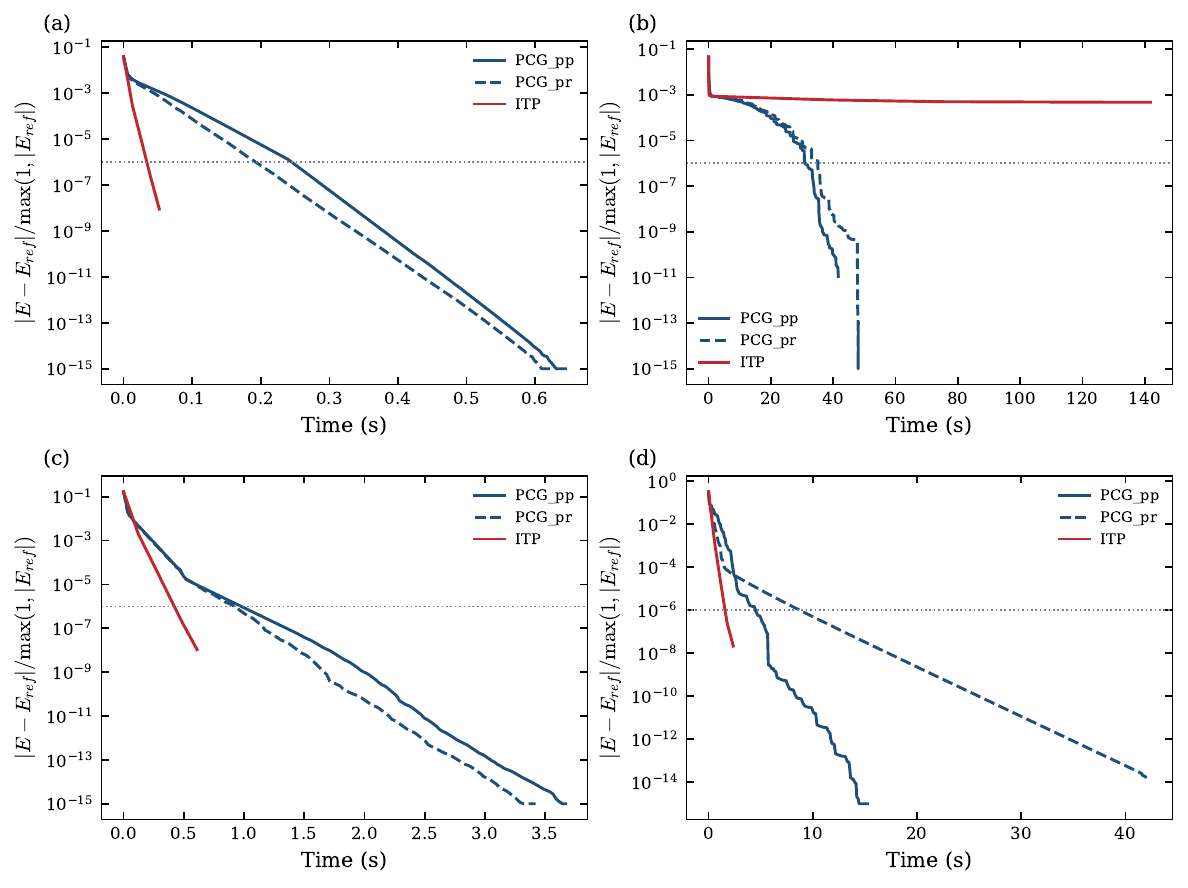}
\caption{Time-to-accuracy traces: (a) 2D harmonic, (b) rotating 2D lattice, (c) 3D harmonic, (d) trapped 3D self-gravitating. The dotted line marks $10^{-6}$. Energies are compared with the lowest returned candidate of the three methods, with the residual caveat of Table~\ref{tab:itp}.}
\label{fig:itp}
\end{figure}

The preconditioned and plain Polak--Ribi\`ere variants and a separately implemented imaginary-time split-step flow were started from the same saved seed on the same GPU. The reference energy is the lowest of their returned candidate energies, with its residual reported, rather than an assumed exact ground-state energy. The metric is $|E-E_{\rm ref}|/\max(1,|E_{\rm ref}|)$. Table~\ref{tab:itp} and Fig.~\ref{fig:itp} show single time-to-accuracy traces, not repeated timing distributions. ITP is independent as an integrator but shares the free-space convolution and diagnostic energy operators; the NumPy/SciPy check of Sec.~\ref{ssec:candidate} supplies the separate functional check.

At the $10^{-6}$ energy target, ITP is $2.0$--$6.4$ times faster than preconditioned CG in the three non-rotating cases. In the rotating lattice, preconditioned CG reaches that target in 30.9\,s whereas ITP does not reach even $10^{-4}$ during its recorded four-stage run. This supports a workload-dependent benefit of CG for the rotating example rather than a universal speed advantage. On the trapped self-gravitating case the preconditioned update reaches $10^{-6}$ in 4.53\,s versus 8.80\,s for plain CG. None of these results proves a global minimum or that an energy target implies the same wavefunction accuracy.

\begin{table}[t]
\centering
\caption{Time to accuracy with version \becrc\ on a Tesla T4. Time to relative energy targets $10^{-4}/10^{-6}$ (s); ``--'' means not attained. $r_{\rm ref}$ is the residual of the returned state furnishing $E_{\rm ref}$. ITP final energies have not been extrapolated in time step.}
\label{tab:itp}
\resizebox{\linewidth}{!}{%
\begin{tabular}{@{}lrrrrr@{}}
\toprule
Case & $E_{\rm ref}$ & $r_{\rm ref}$ & PCG-precond. & PCG-plain & ITP \\
\midrule
2D harmonic, $256^2$ & $5.462457922$ & $1.9\times10^{-8}$ & 0.123/0.248 & 0.094/0.195 & 0.026/0.039 \\
2D lattice, $256^2$ & $3.364203812$ & $1.4\times10^{-7}$ & 19.790/30.922 & 21.334/35.071 & --/-- \\
3D harmonic, $96^3$ & $3.562388157$ & $2.0\times10^{-8}$ & 0.418/0.999 & 0.415/0.922 & 0.244/0.488 \\
3D self-grav., $96^3$ & $-3.438939917$ & $3.8\times10^{-8}$ & 2.342/4.528 & 1.512/8.800 & 1.187/1.780 \\
\bottomrule
\end{tabular}}
\end{table}

\subsection{Large-grid scaling}
\begin{figure}[t]
\centering
\includegraphics[width=0.6\linewidth]{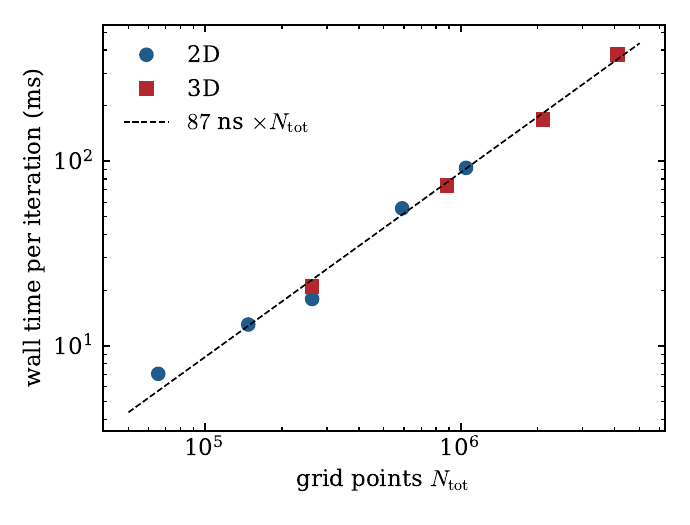}
\caption{Wall time per iteration with version 1.1 versus total grid points on a Tesla T4; the dashed line is $87\,$ns per point. The per-point cost stays within 68--108\,ns across nearly two orders of magnitude in problem size.}
\label{fig:perf}
\end{figure}

Table~\ref{tab:bench} and Fig.~\ref{fig:perf} extend the size range with measurements made with version 1.1 (Tesla T4, PyTorch 2.10, CUDA 12.8, driver 580.159, fixed 200-iteration workload). The cost of 68--108\,ns per grid point and iteration characterizes that version; since version 1.2 the reuse of $\Phi$ lowers the number of convolutions per iteration (Sec.~\ref{ssec:algo}) and the line search has changed since, so these figures are not a measurement of the present code. The point of the table is the near-linear scaling with $N_{\rm tot}$, not an accelerator-independent bound.

\begin{table}[t]
\centering
\caption{GPU benchmark with version 1.1 (double precision, fixed 200 iterations of a self-gravitating case). $N_{\rm tot}$ is the total number of grid points; the last column is the cost per point per iteration. All grids of the run are listed. Tesla T4.}
\label{tab:bench}
\begin{tabular}{@{}lrrS[table-format=3.1]S[table-format=3.1]@{}}
\toprule
 & $N$ & {$N_{\rm tot}$} & {ms/iter} & {ns/pt/iter} \\
\midrule
2D & 256  & 65\,536    & 7.1   & 107.6 \\
2D & 384  & 147\,456   & 13.0  & 88.4 \\
2D & 512  & 262\,144   & 17.9  & 68.4 \\
2D & 768  & 589\,824   & 55.6  & 94.2 \\
2D & 1024 & 1\,048\,576 & 92.0 & 87.8 \\
3D & 64   & 262\,144   & 21.0  & 80.1 \\
3D & 96   & 884\,736   & 73.9  & 83.6 \\
3D & 128  & 2\,097\,152 & 167.9 & 80.1 \\
3D & 160  & 4\,096\,000 & 379.0 & 92.5 \\
\bottomrule
\end{tabular}
\end{table}

\section{Software description}
\label{sec:software}

\subsection{Installation and environment}
\label{ssec:install}
\becgpp\ is a pure-Python package with three run-time dependencies: PyTorch~\cite{Paszke2019} ($\ge2.0$; the array, FFT and special-function backend, GPU or CPU), NumPy and Matplotlib. It needs Python~3.9 or newer and no compilation step. The environment is a single command,
\begin{lstlisting}[language=bash]
python -m pip install .
\end{lstlisting}
Run this command inside the extracted program directory; it installs the dependencies declared in \texttt{pyproject.toml}. The program files supplied with this article are version \becver; the development repository holds the same version under that tag. PyTorch selects the accelerator itself, so the same install runs on a workstation CPU and on a GPU node (double precision throughout, Sec.~\ref{sec:perf}) without any change. A one-line smoke test runs the analytic gate of Sec.~\ref{sec:verify} and prints the relative errors of Table~\ref{tab:validation}:
\begin{lstlisting}[language=bash]
python -c "from becgpp import default_cfg, run; run(default_cfg(mode='validate'))"
\end{lstlisting}
The same gate, together with unit tests of the virial identity for every kernel, the kernel limits and the unit conversion, and an audit suite (the energy gradient against $H_{\rm GP}$ by finite differences for every kernel and dimension, kernel symmetry, $\mu=\langle H_{\rm GP}\rangle$, exact non-interacting energies, vortex counting, and a regression test for every defect fixed since release), runs under \texttt{pytest} in continuous integration on every push (Python 3.9, 3.11 and 3.12, CPU), so successful jobs document those checks in the recorded environments; a badge does not certify every supported hardware/software combination. A reference test run, \texttt{examples/cpu\_test\_run.py}, exercises the gate and seven small configurations covering every kernel and geometry in about a minute on a CPU, and with \texttt{--check} compares the results with the reference output shipped in \texttt{data/sample\_output/}. The scripts that produce every table and figure of Secs.~\ref{sec:verify}--\ref{sec:perf} are shipped in \texttt{benchmarks/}, together with their raw outputs (\texttt{benchmarks/results/}) and a script that turns those into the tables and figures; the historical scripts record their environments. The new controlled shift/step study is explicitly CPU-only, while the separate release-regression and trapped-3D refinement cells require CUDA.

\subsection{Implementation aspects}
\label{ssec:impl}
The package is organized by responsibility into small single-purpose modules: the grid and spectral operators (\texttt{grid}), the free-space convolution kernels (\texttt{interactions}), the energy, Hamiltonian and observables (\texttt{operators}), the Thomas--Fermi dispatcher (\texttt{thomasfermi}), the seeds (\texttt{seeds}), the preconditioned conjugate-gradient solver (\texttt{solvers}), the diagnostic bundle (\texttt{diagnostics}), the unit conversion (\texttt{units}), and the run modes and command-line driver (\texttt{modes}, \texttt{cli}). A run is a plain configuration dictionary threaded through these modules, which keeps the physics free of any hard-coded case and lets a study be scripted, serialized to YAML/JSON, or driven from the command line without touching the solver.

All arrays are PyTorch tensors, and every floating-point quantity is IEEE double precision (\texttt{float64} for real fields, \texttt{complex128} for the wavefunction and the Fourier transforms). Double precision is not optional here: as Sec.~\ref{sec:perf} explains, the gravitational coupling can be many orders of magnitude weaker than the contact term, and single precision loses it. The device is selected once at import (CUDA when available, otherwise the CPU) and every tensor is created on it, so the identical code path runs on a workstation and on a GPU node; PyTorch dispatches the fast Fourier transforms of Sec.~\ref{ssec:disc} to the vendor FFT library on either. The kinetic operator, the spatial derivatives entering angular momentum, the Sobolev preconditioner and the long-range convolution all use fast Fourier transforms, so each trial requires a bounded number of transforms on tensors of size $N^{d}$ (Sec.~\ref{ssec:algo}); the dominant memory cost is the zero-padded convolution grid, a factor two larger per side ($2^d$ in volume), which sets the largest tractable $N$ on a given card; \texttt{make\_grid} estimates the peak memory of a run and warns before an oversized 3D grid is attempted. The free-space kernel of Eq.~\eqref{eq:selfterm} depends only on the geometry and spacing, so its Fourier transform is built once and cached across iterations and across a sweep; the Thomas--Fermi extraction is cached the same way. State is made durable by checkpointing the wavefunction with \texttt{torch.save} after each converged solve, which is what lets a re-run resume and a sweep warm-start (Sec.~\ref{ssec:output}). The analytic gate of Sec.~\ref{sec:verify} is wired as a \texttt{pytest} test and run in continuous integration on every push, so a regression in any kernel, the Landau-level algebra, the kernel order or the virial identity is caught automatically rather than at submission time. The defaults of \texttt{default\_cfg} describe a small, safe problem (a non-rotating 2D repulsive gas, no long-range term, $N=128$): rotation, the long-range coupling and large grids are switched on explicitly.

\subsection{A first example}
\label{ssec:example}
A run is fixed by one configuration object and a \texttt{mode}. The physical parameters (dimension, trap exponent $s$, rotation $\Omega$, couplings $\beta_2,\beta_3,\GC$, kernel) and the numerical parameters (box $L$, grid $N$, seed, tolerances) are the keys of \texttt{default\_cfg}; overriding a key changes only that setting. Figure~\ref{fig:code} shows a complete run, namely the rotating harmonic condensate of Sec.~\ref{sec:results} (a repulsive gas at $\Omega=0.9$ with no long-range term, started from a triangular seed so the solver lands on the vortex-lattice branch), through the Python API (top) and the equivalent command line (bottom).

\begin{figure}[H]
\begin{lstlisting}
from becgpp import default_cfg, run, paths

paths.configure("./out")             # CSVs, figures and checkpoints go here

cfg = default_cfg(
    mode="single", dimension="2D", s=2, Omega=0.9,
    beta2=200, beta3=0, G_C=0, kernel="none",  # repulsive contact, no long range
    seed="triangular", nseeds=3,               # start on the vortex-lattice branch
    L=12, Ngrid=384)

diag = run(cfg)                      # minimize, save figures, return diagnostics
print(diag["E"], diag["Nv"], diag["w_LLL"])  # energy, vortex count, LLL weight
\end{lstlisting}
\vspace{2pt}
\begin{lstlisting}[language=bash]
becgpp --mode single --dimension 2D --Omega 0.9 --beta2 200 \
       --kernel none --seed triangular --nseeds 3 --L 12 --Ngrid 384 --outdir ./out
\end{lstlisting}
\caption{First-example run (Sec.~\ref{ssec:example}): the Python API (top) and the equivalent command line (bottom), computing the $\Omega=0.9$ vortex-lattice configuration of Fig.~\ref{fig:lattice}(a,b). The command line reads the same keys from flags or a YAML file.}
\label{fig:code}
\end{figure}

The call minimizes the energy, writes density and phase maps and an available Thomas--Fermi overlay under \texttt{out/fig/}, appends a row to \texttt{single\_summary.csv}, and returns the diagnostic dictionary. Figure~\ref{fig:lattice}(a,b) shows the recorded state for this physical configuration; vortex counts and final energies must be read from each run's diagnostics because seed selection and minimizer history can change the attained branch. Changing a coupling or kernel selects a new problem, but matching a showcase requires its complete saved configuration, including box, grid, seed and tolerances. In particular, changing only \texttt{dimension="3D"} retains $N=384$, so it requests a $384^3$ grid and can exceed device memory. The small \texttt{examples/cpu\_test\_run.py} and the full configurations in the reproducibility data provide suitable starting points.

\subsection{Run modes}
\label{ssec:modes}
The interface follows the configuration-object convention of the established Gross--Pitaevskii packages~\cite{Antoine2014,Gaidamour2026}: a single dictionary carries the physical and numerical parameters, and a \texttt{mode} key selects the task performed with them. \becgpp\ deliberately exposes a small set of general, configuration-driven tasks rather than a fixed catalogue of pre-built experiments, so that none of them hard-codes a physical case (Table~\ref{tab:modes_run}). \texttt{single} computes one ground state and its diagnostics; \texttt{sweep} varies exactly one numeric key over a user-supplied list while holding every other key fixed, trying at each point both the previous converged state and \texttt{nseeds} fresh seeds and keeping the lowest-energy result (Sec.~\ref{ssec:stop}); \texttt{convergence} refines the grid, box and zero-padding at fixed physics and reports the trends of Sec.~\ref{sec:verify}; \texttt{tf\_only} returns the Thomas--Fermi envelope of Sec.~\ref{ssec:tf} without solving; \texttt{validate} runs the analytic gate of Sec.~\ref{sec:verify}; and \texttt{smoke} chains the gate with one small solve as a fast end-to-end check of a fresh install. A figure set for a new study is assembled by scripting \texttt{single} and \texttt{sweep} over one's own list of configurations, exactly as the results of Sec.~\ref{sec:results} were produced; the complete showcase configurations, seeds and per-run wall times for Table~\ref{tab:singles} are included in the new CUDA evidence.

\begin{table}[t]
\centering
\caption{The six run modes, each selected by the \texttt{mode} key and driven entirely by the configuration (no physical case is hard-coded). The right column is a minimal Python call; the command line mirrors it flag-for-flag (Sec.~\ref{ssec:example}).}
\label{tab:modes_run}
\resizebox{\linewidth}{!}{%
\begin{tabular}{@{}lll@{}}
\toprule
\texttt{mode} & Task & Minimal call \\
\midrule
\texttt{single}      & one ground state $+$ diagnostics        & \texttt{run(default\_cfg(mode="single", dimension="3D", G\_C=20, kernel="newton"))} \\
\texttt{sweep}       & vary one key, rest fixed                 & \texttt{run(default\_cfg(mode="sweep", sweep\_param="G\_C", sweep\_values=[5,10,20], nseeds=3))} \\
\texttt{convergence} & refine $N$/box/pad at fixed physics      & \texttt{run(default\_cfg(mode="convergence", conv\_Ngrids=[96,128,192]))} \\
\texttt{tf\_only}    & Thomas--Fermi envelope only              & \texttt{run(default\_cfg(mode="tf\_only", beta2=200))} \\
\texttt{validate}    & analytic gate (Sec.~\ref{sec:verify})    & \texttt{run(default\_cfg(mode="validate", validate\_N=512))} \\
\texttt{smoke}       & gate $+$ one small solve                 & \texttt{run(default\_cfg(mode="smoke", dimension="2D"))} \\
\bottomrule
\end{tabular}}
\end{table}

\subsection{Data output}
\label{ssec:output}
{\sloppy
In single and sweep modes, with output options enabled, each computed state produces four artifacts under the chosen output directory, all in the trap units of Sec.~\ref{sec:units} and convertible to physical units by \texttt{outputs\_to\_physical}. First, one row is appended to a plain CSV (\texttt{single\_summary.csv}, or \texttt{sweep\_<tag>\_<param>.csv} in a sweep) carrying the complete diagnostic set of Sec.~\ref{sec:diag}: the energy components, chemical potential $\mu$, angular momentum $\langle\Lz\rangle$, vortex count $N_v$, LLL weight $\wLLL$ and parameter $\lambda_{\rm LLL}$, the mass-quantile radii $R_{50},R_{90},R_{99}$ and points per $R_{90}$, the oblateness, the virial residual, the stop reason, the Thomas--Fermi comparison (\texttt{tf\_kind}, $R_{90}^{\mathrm{TF}}$, $\rho_0$) and, in a sweep, the branch retained and the energies of all candidates. Second, a per-run JSON record (\texttt{<rid>.json}) stores the full configuration together with every diagnostic and the code version and device, a machine-readable provenance record that reproduces or post-processes the run without re-solving. Third, a checkpoint (\texttt{ckpt/<rid>.pt}) holds the wavefunction; a later run with the same configuration reloads it and resumes rather than restarting, and a sweep uses it internally to warm-start the next point. Fourth, the density, phase and Thomas--Fermi-overlay figures are written as title-free PDF/PNG with labelled colour bars for direct inclusion in a manuscript. Because each run also records the code version, device and wall time, a released dataset is self-describing. With \texttt{record\_trace=True} the solver additionally keeps its convergence history (wall time, iteration, energy and residual after every accepted step), from which the time-to-accuracy comparison of \texttt{benchmarks/itp\_timing.py} (Sec.~\ref{sec:perf}) is drawn.
\par}

\section{Conclusion}
\label{sec:concl}

\becgpp\ minimizes one configurable Gross--Pitaevskii--Poisson functional across trapped and anharmonic gases, rotating vortex lattices up to critical rotation, cubic--quintic droplets, and trapped and free self-gravitating condensates in two, three and quasi-two dimensions. The implementation is assessed by an analytic gate for every kernel, a kernel-order and grid-convergence sweep, a virial identity valid for every kernel, a Thomas--Fermi reference where its assumptions apply, and agreement with the Schr\"odinger--Newton and polytropic limits and with an independent imaginary-time solver. The conjugate-gradient minimizer converges rotating vortex lattices on which imaginary-time relaxation stalls, while for smooth non-rotating states a well-tuned imaginary-time flow can reach a given energy accuracy sooner (Table~\ref{tab:itp}).

What the present version does not do is evolve the state in real time; a time-splitting spectral propagator~\cite{BaoJaksch2003,Bao2006,Gaidamour2026} would let it address dynamical questions (vortex nucleation, collective modes, collapse thresholds) on the same footing, and is the natural next addition, along with a dipolar convolution kernel~\cite{Lahaye2009} and multi-component mixtures. The largest three-dimensional runs remain bounded by GPU memory; a Vico--Greengard truncated kernel~\cite{Vico2016} would raise the accuracy at fixed resolution beyond the present second order, and a self-consistent axial width would extend the quasi-two-dimensional kernel beyond the frozen-Gaussian reduction.

\section*{CRediT authorship contribution statement}
\textbf{Bao-Duy Le:} Conceptualization, Methodology, Software, Validation, Formal analysis, Investigation, Visualization, Writing -- original draft. \textbf{Dinh-Thi Nguyen:} Conceptualization, Methodology, Formal analysis, Supervision, Writing -- review \& editing.

\section*{Declaration of competing interest}
The authors declare that they have no known competing financial interests or personal relationships that could have appeared to influence the work reported in this paper.

\section*{Funding}

\section*{Data availability}
The program files (\becgpp\ version \becver: source code, configuration examples, tests and benchmark scripts) are supplied with the submission and are available at \url{https://github.com/Duyle0503/becGPP} under the MIT license, tag \texttt{v1.2.2}. Archival deposition in the CPC Program Library on Mendeley Data will follow the journal procedure; no completed deposit or repository DOI is claimed here. The accompanying reproducibility data contain, for every table and figure, the configuration, the version of the program that produced it (Table~\ref{tab:prov}), the raw results and, where applicable, the saved states, together with the complete logs of the verification runs, including runs that did not meet their predeclared criteria.

\section*{Acknowledgments}
The computations were performed on GPU instances provided free of charge by Kaggle.

\bibliographystyle{elsarticle-num}
\bibliography{references}

\end{document}